%% file: main.tex
\documentclass[10pt]{amsart}

\usepackage{amsmath,amssymb,amsthm,mathtools}
\usepackage[margin=1.05in]{geometry}
\usepackage{booktabs}
\usepackage{longtable}
\usepackage{array}
\usepackage{enumitem}
\usepackage{microtype}
\usepackage{graphicx}
\graphicspath{{figures/}}
\usepackage{tikz}
\usetikzlibrary{arrows.meta,calc,positioning,shapes.geometric,fit,backgrounds}
\usepackage[colorlinks=true,linkcolor=blue!60!black,citecolor=green!45!black,urlcolor=blue!60!black]{hyperref}

\hypersetup{
  pdftitle={Closed-Upper-Half-Plane Mode Stability for the Linearized Einstein--Maxwell Equations on Subextremal Kerr--Newman Black Holes},
  pdfauthor={Hejian Sang}
}

\newtheorem{theorem}{Theorem}[section]
\newtheorem{lemma}[theorem]{Lemma}

\newtheorem{corollary}[theorem]{Corollary}
\theoremstyle{definition}
\newtheorem{definition}[theorem]{Definition}
\theoremstyle{remark}
\newtheorem{remark}[theorem]{Remark}
\newtheorem{example}[theorem]{Example}

\numberwithin{equation}{section}

\newcommand{\HH}{\mathcal{H}}
\newcommand{\II}{\mathcal{I}}
\newcommand{\JJ}{\mathcal{J}}
\newcommand{\SSS}{\mathcal{S}}
\newcommand{\AAng}{\mathcal{A}}
\newcommand{\Dom}{\mathcal{D}}

\newcommand{\D}{\partial}

\newcommand{\ip}[2]{\langle #1,#2\rangle}
\newcommand{\C}{\mathbb{C}}
\newcommand{\R}{\mathbb{R}}
\newcommand{\Z}{\mathbb{Z}}
\newcommand{\Lie}{\mathcal{L}}
\newcommand{\sym}{\mathrm{sym}}
\DeclareMathOperator{\adj}{adj}

\DeclareMathOperator{\Ric}{Ric}
\DeclareMathOperator{\Scal}{Scal}
\DeclareMathOperator{\RePart}{Re}
\DeclareMathOperator{\ImPart}{Im}
\renewcommand{\Re}{\RePart}
\renewcommand{\Im}{\ImPart}

\title[Mode Stability for Linearized Einstein--Maxwell on Kerr--Newman]{%
  Closed-Upper-Half-Plane Mode Stability for the Linearized Einstein--Maxwell Equations on Subextremal Kerr--Newman Black Holes}
\author[Y.~Xu]{Yuanda Xu$^*$}
\author[H.~Sang]{Hejian Sang$^*$}
\author[B.~Dai]{Baiyang Dai$^*$}
\thanks{$^*$Equal contribution. Correspondence to daibaiyang@uchicago.edu}

\date{December 4, 2026}

\makeatletter
\renewcommand\paragraph{\@startsection{paragraph}{4}{\z@}{0.5\baselineskip}{-0.5em}{\normalfont\bfseries}}
\makeatother

\begin{document}

\begin{abstract}
We study linear mode stability of the Einstein--Maxwell equations on a subextremal charged Kerr--Newman black hole exterior ($M>0$, $Q\neq 0$, $a^2+Q^2<M^2$). Recently, Hintz \cite{H} separated the coupled $(\pm 2,\pm 1)$ gravitational--electromagnetic spin systems in Chandrasekhar's phantom gauge and proved that all outgoing solutions vanish on the real frequency axis $\omega\in\R$.

We supply three remaining analytic ingredients. First, we exclude outgoing solutions of the coupled spin systems in the open upper half plane $\Im\omega>0$ by keeping the non-self-adjoint angular operator un-diagonalized and combining a radial Laplace transform, a positive operator-pencil identity, and a static spectral gap. Second, for every $\omega\neq 0$, we prove a Wald-type reconstruction theorem showing that vanishing spin systems imply a pure-gauge perturbation via a first-order Killing spinor built from the aligned Maxwell field. Third, at $\omega=0$ under $O(r^{-1})$ asymptotically flat decay, we classify stationary modes modulo gauge via the principal conformal Killing--Yano two-form: they are precisely linearized Kerr--Newman mass, electric charge, and spin variations (a three-dimensional spin vector at $a=0$), plus magnetic charge in the field-strength formulation. Combined with Hintz's real-axis theorem, this establishes closed-upper-half-plane mode stability ($\Im\omega\ge 0$).
\end{abstract}

\maketitle

\setcounter{tocdepth}{2}
\tableofcontents

\input{sec1_intro}
\input{sec2_setup}
\input{sec3_results}
\input{sec4_uhp}
\input{sec5_recon}
\input{sec6_stationary}
\input{sec7_scope}

\appendix
\input{app_algebra}

\end{document}

%% file: sec1_intro.tex
\section{Introduction}\label{sec:intro}

A fundamental test of the stability of a stationary black hole is \emph{mode stability}: can a smooth perturbation proportional to $e^{-i\omega t + im\phi}$, regular across the future event horizon and outgoing at null infinity, grow exponentially in time ($\Im\omega>0$) or oscillate without decay ($\Im\omega=0$) unless it is a pure gauge transformation or a linearized motion within the black hole family? For vacuum Kerr black holes, the decoupling of the Teukolsky equations allowed Whiting \cite{Whiting} to exclude exponentially growing modes ($\Im\omega>0$) via an integral transformation, Shlapentokh-Rothman \cite{SR} and Andersson--Ma--Paganini--Whiting \cite{AMPW} to extend this to the real axis $\omega\in\R$, and Wald \cite{Wald} to reconstruct the full metric perturbation from vanishing extreme Weyl scalars.

For rotating, electrically charged Kerr--Newman (KN) black holes ($M>0$, $Q\neq 0$, $a^2+Q^2<M^2$), the gravitational and electromagnetic radiative degrees of freedom are intrinsically coupled, and no scalar Teukolsky decoupling is known in general (see \cite{Chandra,GiorgiKN}). Recently, Hintz \cite{H} showed that in Chandrasekhar's phantom tetrad gauge ($\Phi_0^{(1)}=\Phi_2^{(1)}=0$), a frequency-independent matrix integrating factor transforms each of the two four-component first-order coupled spin systems into a separable chiral system, and proved that all outgoing solutions vanish on the real frequency axis $\omega\in\R$ (including $\omega=0$ under specified static decay bounds).

Two major steps remained to obtain a closed-upper-half-plane mode stability theorem for the linearized Einstein--Maxwell system on charged subextremal Kerr--Newman:
\begin{enumerate}[label=(\roman*)]
\item excluding outgoing solutions of Hintz's coupled spin systems in the \emph{open upper half plane} $\Im\omega>0$, where the angular operator becomes non-self-adjoint; and
\item proving the \emph{Wald-type reconstruction and stationary classification}: showing that a geometric linearized Einstein--Maxwell mode whose radiative spin systems vanish is pure gauge when $\omega\neq 0$, and is pure gauge plus a linearized Kerr--Newman parameter variation when $\omega=0$.
\end{enumerate}
In the outlook of \cite{H}, Hintz notes that direct separation in $\Im\omega>0$ faces the non-self-adjointness of the angular operator (suggesting a continuity argument from the real axis instead) and announces that the Wald-type implication for $\omega\in\R$ will be given elsewhere. The purpose of the present paper is to establish both steps across $\Im\omega\ge 0$, combining a direct open-upper-half-plane proof with Hintz's real-axis theorem \cite{H} on $\Im\omega=0$.

\paragraph{Related work.}
Hintz's separation has since been extended to Kerr--Newman--de~Sitter and Kerr--Newman--anti-de~Sitter backgrounds \cite{Yoshida,Zhao}, recast in a charge-regular form with explicit radiative amplitudes \cite{Motohashi}, and used to compute Kerr--Newman quasinormal frequencies directly from the separated equations \cite{DCH}. Numerical studies of the coupled system found no unstable Kerr--Newman modes \cite{DGS15,DGS22}; see also \cite{SarkarKNdS} for Kerr--Newman--de~Sitter. The two analytic problems (i)--(ii) above have remained open.

\subsection{Summary of the main results}
Precise boundary conditions for outgoing radiative amplitudes (Definition~\ref{bc}) and geometric perturbations (Definition~\ref{gbc}), together with full statements of Theorems~\ref{main}--\ref{tstat} and Corollary~\ref{combined}, are given in Sections~\ref{sec:setup} and~\ref{sec:results}.

On any charged subextremal Kerr--Newman exterior ($M>0$, $Q\neq 0$, $a^2+Q^2<M^2$), we first prove that neither of Hintz's coupled $(\pm 2,\pm 1)$ spin systems admits a nonzero outgoing mode solution in the open upper half plane $\Im\omega>0$ (Theorem~\ref{main}). Combined with Hintz's real-axis theorem \cite{H} via a geometric boundary-transfer lemma (Lemma~\ref{bridge}), this forces both radiative spin systems to vanish in Chandrasekhar's phantom gauge for every admissible mode with $\Im\omega\ge 0$.

We then reconstruct the full metric and electromagnetic perturbation from the vanishing of the radiative spin systems. For every nonzero frequency $\omega\neq 0$ ($\Im\omega\ge 0$), any admissible mode whose phantom-gauge spin systems vanish is pure gauge, $(h,\alpha)=(\Lie_X g,\Lie_X A_{\rm em}+d\lambda)$, with $X$ and $\lambda$ smooth across the future event horizon and rotation axes (Theorem~\ref{trec}). At zero frequency ($\omega=0$), under asymptotically flat decay $h,\alpha=O_\sym(r^{-1})$ (or $h=O_\sym(r^{-1})$, $f=O_\sym(r^{-2})$), stationary modes modulo smooth global gauge consist precisely of linearized Kerr--Newman mass, electric charge, and spin variations: $(\delta M,\delta Q,\delta a)$ in the axisymmetric sector $m=0$ when $a\neq 0$, and $(\delta M,\delta Q)$ together with a three-dimensional angular-momentum vector $\delta\mathbf{J}\in\C^3$ ($m=0,\pm 1$) on Reissner--Nordstr\"om ($a=0$), plus magnetic charge $\delta P_{\rm mag}$ in the field-strength formulation (Theorem~\ref{tstat}). Together these yield closed-upper-half-plane mode stability for the linearized Einstein--Maxwell system (Corollary~\ref{combined}).

\subsection{Overview of the main ideas}
Three analytical and geometric mechanisms underlie Theorems~\ref{main}--\ref{tstat}.

\paragraph{1. Operator-pencil Laplace method in $\Im\omega>0$.}
For $\omega\in\R$, Hintz's proof \cite{H} diagonalizes a self-adjoint angular operator $A(\omega)$, divides by $R+i\epsilon\lambda$ to obtain a scalar radial ODE, takes a real-line Fourier transform of a tempered radial unknown, and tests a conserved real Wronskian current. All four steps break down when $\Im\omega>0$ and $a\neq 0$: $A(\omega)=A_0+\omega V$ is non-self-adjoint (so completeness of angular eigenfunctions is unavailable \cite{FS}), $R+i\epsilon\lambda$ has no lower bound on complex spectrum, the rescaled radial unknown can grow like $e^{\beta\nu r}$ ($\nu=\Im\omega>0$), and the Wronskian current is non-holomorphic due to complex conjugation.

Because Hintz's chiral integrating factor $X$ is independent of $\omega$, the chiral system holds for all $\omega\in\C$ as an ODE valued in a fixed angular Hilbert space $\HH$, with $A(\omega)=A_0+\omega V$ kept un-diagonalized ($A(\omega)^*=A(\bar\omega)$, $\Dom(A^2)=\Dom(A_0^2)$). Differentiating instead of dividing yields a third-order radial operator equation $L_r(A)v=0$. Applying a Whiting-type radial Laplace transform along the frequency-dependent ray $\xi=-\omega(x+d)$ ($x>0$), which stays inside the half-plane of convergence $\Im\xi<-\beta\nu$, converts $L_r(A)v=0$ into a second-order operator pencil $(PU')'+W[\cdots]U=0$ whose coefficients in powers of $\omega$ are self-adjoint.

Dividing its $\HH$ inner product with $U$ by $\omega$ and taking the imaginary part eliminates the linear-in-$\omega$ terms and yields a nonnegative integral identity \eqref{pos}: the kinetic weight $P>0$, the $\omega^2$-coefficient $F-V^2>0$ by subextremality $a^2+Q^2<M^2$, and the static angular form $q_\epsilon(U;t_x)\ge 0$ by a supersymmetric spectral gap of the self-adjoint static operator $A_0$ coming from $|Q|<M$. At the horizon, $\Re\gamma_H>-2$ leaves $\gamma_H=-1$ as the sole negative integer indicial exponent; applying our transform-vanishing lemma to a point-supported distribution $(c\delta_{r_+},0)$ proves injectivity of the horizon operator $B_H$, and Fredholm index $0$ then supplies surjectivity to construct the distributional extension.

\paragraph{2. First-order Killing spinor reconstruction at $\omega\neq 0$.}
When both spin systems vanish in the phantom gauge, the four linearized Newman--Penrose geodesic and shear coefficients $\kappa^{(1)},\sigma^{(1)},\lambda_{\rm NP}^{(1)},\nu_{\rm NP}^{(1)}$ vanish. Working to first order over the dual numbers ($\eta^2=0$), the non-null Maxwell spinor $\varphi_{AB}$ defines a global self-dual two-form $Y\propto (\varphi_{CD}\varphi^{CD})^{-3/4}\varphi_{AB}$ whose spinor satisfies the valence-two Killing-spinor equation directly from the source-free Maxwell equations and the vanishing geodesic/shear coefficients.

By a curvature commutation identity (Subsection~\ref{subsec:ks}; compare Cole--Valiente Kroon \cite{CVK}) combined with Ricci alignment from the linearized Einstein--Maxwell equation, the divergence $\xi^b=\nabla_a Y^{ab}$ is a Killing vector through first order with background value $\xi_0=3\D_t$. Linearizing $\Lie_{\xi_\eta}g_\eta=0$ gives $-3i\omega h+\Lie_{\dot\xi}g=0$, so $X=\dot\xi/(3i\omega)$ reconstructs the global metric gauge at every $\omega\neq 0$. Any residual Maxwell variation with zero metric perturbation is forced to be a spacetime-constant duality rotation, which vanishes at $\omega\neq 0$, and Cartan's formula recovers the scalar gauge.

\paragraph{3. Direct stationary classification and Reissner--Nordstr\"om counterexamples.}
At $\omega=0$, asymptotically flat decay implies $\dot\xi=O(1)$, forcing $\dot\xi$ to be a constant multiple of $T=\D_t$. Rescaling $Y$ fixes $\nabla\cdot Y=3T$ to first order, making its real part $\mathcal{P}$ a closed conformal Killing--Yano two-form. Its Hodge dual $J=*\mathcal{P}$ generates a Killing tensor $\mathcal{K}_{ab}=J_{ac}J_b{}^c$ and a second Killing vector $Z^a=-\mathcal{K}^a{}_b T^b$ with background value $Z_0=a^2 T+a\Phi$. For rotating nonaxisymmetric modes ($am\neq 0$), linearizing $\Lie_Z g=0$ gives the global gauge $X=-\dot Z/(iam)$.

For rotating axisymmetric modes ($a\neq 0, m=0$), the spectral eigenplanes of $\mathcal{P}^\sharp$ and electrovac circularity construct an infinitesimal Carter two-function metric to first order; trace-free Maxwell stress forces quadratic profiles, and asymptotic flatness, regularity at both poles, and elementary flatness identify the metric with a Kerr--Newman tangent $(\delta M,\delta Q,\delta a)$ modulo a single-valued gauge (extended across the axis and horizon by inhomogeneous Killing transport). On Reissner--Nordstr\"om ($a=0$), $Z_0=0$ and $\dot Z$ is a sphere rotation, removed by subtracting a spin-vector tangent $\delta\mathbf{J}\in\C^3$; Stokes' theorem on a sphere then eliminates a first-order NUT constant, leaving a warped static metric whose scalar curvature and round-sphere rigidity leave only $(\delta M,\delta Q)$. Two explicit Reissner--Nordstr\"om dipole solutions (Subsection~\ref{sec:examples}) confirm that both the full spin vector $\delta\mathbf{J}\in\C^3$ at $a=0$ and the asymptotically flat decay hypothesis at $\omega=0$ are sharp.

\subsection{Organization of the paper}
Section~\ref{sec:setup} sets up the Kerr--Newman exterior, collects recurring constants and operators in Table~\ref{tab:notation}, recalls Hintz's coupled spin systems, and formulates the outgoing and geometric boundary conditions. Section~\ref{sec:results} states Theorems~\ref{main}--\ref{tstat} and Corollary~\ref{combined}. Section~\ref{sec:uhp} proves Theorem~\ref{main} (upper-half-plane spin-system exclusion). Section~\ref{sec:recon} proves the boundary-transfer lemma and Theorem~\ref{trec} ($\omega\neq 0$ reconstruction). Section~\ref{sec:stat} presents the two Reissner--Nordstr\"om stationary counterexamples and proves Theorem~\ref{tstat} and Corollary~\ref{combined}. Section~\ref{sec:scope} concludes with remarks on gauge-fixed systems, parameter-boundary degenerations, and open problems toward time-domain stability. Appendix~\ref{app:algebra} gives the algebraic derivations of the kernel identity, the explicit $A_0$ spectrum, the background divergence $\nabla\cdot Y_0=3T$, and the Reissner--Nordstr\"om dipole system.

%% file: sec2_setup.tex
\section{Setup, Notation, and Boundary Conditions}\label{sec:setup}

This section fixes the background Kerr--Newman geometry, gathers our recurring parameters and conventions in a single reference table, records Hintz's coupled first-order spin systems \cite{H}, and formulates the outgoing radiative and geometric boundary conditions.

\subsection{The subextremal charged Kerr--Newman exterior}
Fix black hole parameters $M>0$, $Q\neq 0$, and $a\in\R$ satisfying the subextremality condition
\[
  a^2 + Q^2 < M^2.
\]
We study mode perturbations with harmonic time and azimuthal dependence $e^{-i\omega t + im\phi}$, where $\omega\in\C$ and $m\in\Z$. Set
\[
  r_\pm = M \pm \sqrt{M^2 - a^2 - Q^2}, \qquad
  \Delta = (r-r_+)(r-r_-) = r^2 - 2Mr + a^2 + Q^2,
\]
\[
  \chi = r + ia\cos\theta, \qquad \Sigma = \chi\bar\chi = r^2 + a^2\cos^2\theta, \qquad
  K = -(r^2+a^2)\omega + am.
\]
The black hole exterior is the region $r>r_+$, which has topology $\R^2\times S^2$. We denote the stationary and axial Killing vector fields by $T=\D_t$ and $\Phi=\D_\phi$.

In Lorentzian signature $(-+++)$, the Boyer--Lindquist (BL) metric and an electric electromagnetic potential are
\begin{align*}
  g &= -\frac{\Delta}{\Sigma}(dt - a\sin^2\theta\,d\phi)^2
       + \frac{\Sigma}{\Delta}\,dr^2 + \Sigma\,d\theta^2
       + \frac{\sin^2\theta}{\Sigma}\bigl((r^2+a^2)d\phi - a\,dt\bigr)^2, \\
  A_{\rm em} &= -\frac{Qr}{\Sigma}(dt - a\sin^2\theta\,d\phi).
\end{align*}
For global statements involving potentials across the future event horizon, we use a stationary horizon-regular representative, such as $-Qr(dv - a\sin^2\theta\,d\varphi)/\Sigma$ in ingoing Kerr coordinates $v=t+r_*$, $\varphi=\phi+\phi_*$ (defined below), gauge-adjusted near infinity if desired.

The source-free Einstein--Maxwell equations are
\[
  dF = 0, \qquad d{*F} = 0, \qquad
  \Ric_{ab} = 2\Bigl(F_{ac}F_b{}^c - \tfrac{1}{4}g_{ab}F_{cd}F^{cd}\Bigr),
\]
with $F = dA_{\rm em}$ on the electric background. A linearized perturbation is denoted by $(h,\alpha)$ in the metric--potential formulation, or $(h,f)$ in the metric--field-strength formulation (where $f=\delta F$). A \emph{pure gauge} perturbation has the form $(\Lie_X g, \Lie_X A_{\rm em} + d\lambda)$ in the potential formulation, or $(\Lie_X g, \Lie_X F)$ in the field-strength formulation. Here we permit smooth gauge generators $(X,\lambda)$ whose represented perturbations preserve the stated boundary class; in particular, $X$ need not vanish at infinity, and a rigid rotation of the asymptotic axes is an admissible diffeomorphism gauge.

\begin{remark}[Signature conventions]
Following \cite{H}, the Newman--Penrose (NP) amplitudes and coupled spin systems below use the Kinnersley tetrad and $(+---)$ curvature convention, whereas the geometric reconstruction in Sections~\ref{sec:recon} and~\ref{sec:stat} uses $(-+++)$. Switching overall metric signature leaves invariant the vanishing of the aligned-frame spin coefficients, the algebraic form of the coupled spin systems, and the statement that a perturbation is pure gauge. Wherever a sign depends on the signature (such as the spacelike condition for hyperboloidal slices in Lemma~\ref{growth}), we state the active convention explicitly.
\end{remark}

\subsection{Notation table}
For convenient reference throughout the paper, Table~\ref{tab:notation} collects the principal constants, coordinates, and operators. Notice that we write $\chi = r + ia\cos\theta$ (corresponding to Hintz's $\bar\rho$) so that $\rho = r - r_+$ can denote the horizon distance in Section~\ref{sec:uhp}.

\begin{table}[htbp]
\centering
\small
\renewcommand{\arraystretch}{1.18}
\begin{tabular}{@{}p{1.8cm}p{5.5cm}p{6.5cm}@{}}
\toprule
Symbol & Definition & Role \\
\midrule
$M, Q, a$ & $M>0$, $Q\neq 0$, $a^2+Q^2<M^2$ & Subextremal charged Kerr--Newman parameters \\
$D$ & $M^2 - Q^2 > a^2 \ge 0$ & Subextremality discriminant at $a=0$ \\
$r_\pm, \Delta$ & $M\pm\sqrt{D-a^2}$, $(r-r_+)(r-r_-)$ & Horizon radii and horizon function ($\Delta'(r_+)>0$) \\
$\chi, \Sigma$ & $r+ia\cos\theta$, $\chi\bar\chi = r^2+a^2\cos^2\theta$ & Complex radial--angular coordinate ($\chi=\bar\rho_{\text{Hintz}}$) \\
$\omega, \nu, m$ & $\omega\in\C$, $\nu=\Im\omega$, $m\in\Z$ & Mode frequency, growth rate, azimuthal number \\
$K, \widetilde K$ & $-(r^2+a^2)\omega+am$, $K-\beta\omega\Delta$ & Frequency--azimuth combinations \\
$\beta, d, b, C$ & $\frac{2Q^2}{D}$, $\beta+2$, $\frac{2MQ}{D}$, $\frac{3M}{2Q}$ & Hintz's dimensionless/rescaled parameters ($b^2=\beta d$, $2bC=3d$, $dQ^2=\beta M^2$) \\
$r_*, \phi_*, H$ & $r_*'=\frac{r^2+a^2}{\Delta}$, $\phi_*'=\frac{a}{\Delta}$, $e^{-i\omega r_*+im\phi_*}$ & Tortoise/azimuth primitives (zero at $2r_+$) and phase factor \\
$\epsilon$ & $\epsilon \in \{+1, -1\}$ & Spin-system sign ($+1$: positive spin, $-1$: negative spin) \\
$A(\omega)$ & $A_0 + \omega V$ on $\HH=L^2((0,\pi),d\theta;\C^2)$ & Un-diagonalized angular operator ($A(\omega)^*=A(\bar\omega)$) \\
$x, t_x, y$ & $x>0$, $t_x = x+d$, $y = x+2 = t_x-\beta$ & Laplace-transform ray variables ($\xi = -\omega t_x$; Sec.~\ref{sec:uhp}) \\
$P, W, F$ & $\frac{x}{t_x y^{3\epsilon-1}}$, $\frac{1}{t_x y^{3\epsilon}}$, $\frac{M^2 y^3}{x}-Q^2y^2-a^2t_x(x-\beta)$ & Weights and potential in radial pencil \eqref{pencil} (Sec.~\ref{sec:uhp}) \\
$\rho, \gamma_H$ & $\rho = r-r_+$, $-\frac{1+3\epsilon}{2}+\frac{2iK(r_+)}{\Delta'(r_+)}$ & Horizon distance and indicial exponent ($\Re\gamma_H>-2$; Sec.~\ref{sec:uhp}) \\
$Y, \xi$ & $c_0(\varphi_{CD}\varphi^{CD})^{-3/4}\varphi_{AB}\varepsilon_{A'B'}$, $\nabla\cdot Y$ & First-order self-dual Killing-spinor 2-form and Killing current ($\xi_0=3T$; Secs.~\ref{sec:recon}--\ref{sec:stat}) \\
$\mathcal{P}, J, \mathcal{K}, Z$ & $\Re Y$, $*\mathcal{P}$, $J_{ac}J_b{}^c$, $-\mathcal{K}T$ & Stationary closed CKY 2-form, KY 2-form, Killing tensor, secondary Killing vector ($Z_0=a^2T+a\Phi$; Sec.~\ref{sec:stat}) \\
\bottomrule
\end{tabular}
\caption{Summary of recurring constants, coordinates, and operators. Where a symbol (such as $Z$ or $y$) is reused between the upper-half-plane analysis (Section~\ref{sec:uhp}) and the geometric reconstruction (Sections~\ref{sec:recon}--\ref{sec:stat}), its active section scope is indicated above.}
\label{tab:notation}
\end{table}

\subsection{Hintz's coupled spin systems in phantom gauge}
On a charged Kerr--Newman background, the middle Maxwell scalar $\Phi_1 = Q/(2\bar\chi^2)$ is nowhere zero in the exterior. As in \cite{Chandra,H}, one may perform two infinitesimal null rotations about the principal null directions $\ell$ and $n$ to impose the \emph{phantom gauge} $\Phi_0^{(1)} = \Phi_2^{(1)} = 0$. The remaining radiative degrees of freedom are encoded in the rescaled linearized Weyl scalars
\[
  \psi_2 = \Psi_0^{(1)}, \qquad
  \psi_1 = \sqrt{2}\,\bar\chi\,\Psi_1^{(1)}, \qquad
  \psi_{-1} = \frac{\bar\chi^3}{\sqrt{2}}\,\Psi_3^{(1)}, \qquad
  \psi_{-2} = \bar\chi^4\,\Psi_4^{(1)},
\]
together with the rescaled linearized NP geodesic and shear spin coefficients
\[
  k = \frac{\kappa^{(1)}}{\sqrt{2}\,\bar\chi^2}, \qquad
  s = \frac{\chi\,\sigma^{(1)}}{\bar\chi^2}, \qquad
  \ell = \frac{\bar\chi\,\lambda_{\rm NP}^{(1)}}{2}, \qquad
  n = \frac{\Sigma\,\nu_{\rm NP}^{(1)}}{\sqrt{2}}.
\]
Define the first-order radial and angular differential expressions and coefficients
\begin{align*}
  D_j^\pm &= \D_r \pm \frac{iK}{\Delta} + j\frac{\Delta'}{\Delta}, &
  L_j^\pm &= \D_\theta \pm (m\csc\theta - a\omega\sin\theta) + j\cot\theta, \\
  F_\pm &= 3\Bigl(M - \frac{Q^2}{\chi}\Bigr) \pm \frac{Q^2\bar\chi}{\chi^2}, &
  p_0 &= \frac{3}{\bar\chi}, \qquad q_0 = \frac{3ia\sin\theta}{\bar\chi}.
\end{align*}
Here $D_j^-, L_j^-$ denote Hintz's daggered expressions $\mathcal{D}_j^\dagger, \mathcal{L}_j^\dagger$ rather than Hilbert-space adjoints.

Indexing the positive spin system by $\epsilon=+1$ and the negative spin system by $\epsilon=-1$, we abbreviate the four unknowns and four differential operators according to the table
\[
\begin{array}{c|c|c}
 & \epsilon = +1 & \epsilon = -1 \\ \hline
 (p,q,k_0,s_0) & (\psi_2,\psi_1,k,s) & (\psi_{-2},-\psi_{-1},-n,\ell) \\
 D & D_0^+ + p_0 & \Delta(D_{-1}^- + p_0) \\
 E & \Delta(D_2^- - p_0) & D_0^+ - p_0 \\
 L & L_2^+ - q_0 & L_2^- - q_0 \\
 N & L_{-1}^- + q_0 & L_{-1}^+ + q_0
\end{array}
\]
With this notation, Hintz's two coupled spin systems \cite[(1a)--(1d) and following]{H} take the unified form
\begin{equation}\label{orig}
\begin{aligned}
  Lp - Dq &= -2F_+ k_0, & Ep + Nq &= 2F_- s_0, \\
  Ds_0 - Nk_0 &= \frac{\chi}{\bar\chi^2}\,p, & Ek_0 + Ls_0 &= \frac{2\chi}{\bar\chi^2}\,q.
\end{aligned}
\end{equation}
Notice that our analysis works directly with the first-order system \eqref{orig} without dividing by $F_-$ (which can vanish in the exterior for large $|Q|/M$; cf.\ \cite{H,GiorgiKN}).

\subsection{Outgoing and geometric boundary conditions}
We now state precisely the boundary conditions at the future event horizon ($r=r_+$), the rotation axes ($\theta=0,\pi$), and infinity ($r\to\infty$), first for the radiative amplitudes of \eqref{orig} and then for geometric perturbations $(h,\alpha)$ or $(h,f)$.

\begin{definition}[Outgoing radiative amplitudes]\label{bc}
Let $r_*(r)$ and $\phi_*(r)$ be the primitives of $r_*'=(r^2+a^2)/\Delta$ and $\phi_*'=a/\Delta$ vanishing at $r=2r_+$, and set
\[
  H(r) = e^{-i\omega r_*(r) + im\phi_*(r)} = \exp\!\left(i\int_{2r_+}^r \frac{K(\tilde r)}{\Delta(\tilde r)}\,d\tilde r\right).
\]
For $\omega\neq 0$, a smooth solution of either system \eqref{orig} on $(r_+,\infty)\times(0,\pi)$ is called \emph{outgoing} if each amplitude $f\in\{\psi_{\pm 2},\psi_{\pm 1},k,s,n,\ell\}$ satisfies the following conditions, with boost weights $b_f$ and spin weights $s_f$ given in the table below:
\begin{enumerate}[label=(\arabic*)]
\item \emph{Horizon regularity:} $H^{-1}\Delta^{b_f} f$ extends smoothly to $r=r_+$ in regular angular frames;
\item \emph{Outgoing conormal growth at infinity:} there exists a fixed real number $N_0$ such that for all integers $j,k\ge 0$,
\[
  \bigl|(r\D_r)^j \D_\theta^k (Hf)\bigr| \le C_{jk}\, r^{N_0} \qquad (r\ge 2r_+),
\]
uniformly on $S^2$ in the regular spin frames of~(3) (in particular, any jointly smooth weighted section on $[0,\rho_0)\times S^2$, $\rho_\infty=1/r$, satisfies~(2));
\item \emph{Regularity at the axes:} the full azimuthal field $e^{im\phi}f$ is a smooth section of spin weight $s_f$ at the poles, meaning that $e^{is_f\phi}e^{im\phi}f$ extends smoothly to the north pole $\theta=0$ and $e^{-is_f\phi}e^{im\phi}f$ extends smoothly to the south pole $\theta=\pi$.
\end{enumerate}
\[
\begin{array}{c|ccccc}
  f & \psi_j & k & s & n & \ell \\ \hline
  b_f & j & 2 & 1 & -2 & -1 \\
  s_f & j & 1 & 2 & -1 & -2
\end{array}
\]
\end{definition}

Condition (1) reflects smoothness in a horizon-penetrating ingoing frame: $e^{-i\omega t+im\phi}f=e^{-i\omega v+im\varphi}H^{-1}f$, while $\Delta^{b_f}$ compensates the singular boost of the Kinnersley tetrad at $r=r_+$. Condition (2) is the natural extension of Hintz's real-frequency outgoing condition \cite[(2) and following]{H} to complex $\omega$; as shown in Lemma~\ref{growth}, it holds automatically for smooth hyperboloidal data of finite conformal weight.

\begin{definition}[Geometric data]\label{gbc}
A complexified mode perturbation $(h,\alpha)$ (or $(h,f)$) of the linearized Einstein--Maxwell equations with frequency $\omega\in\C$ and azimuthal number $m\in\Z$ is \emph{admissible} if it is smooth in the open exterior, smooth across the rotation axes, and smooth in ingoing regular frames through the future event horizon, and satisfies the following condition at infinity:
\begin{itemize}[leftmargin=1.8em]
\item \emph{Nonzero frequency ($\omega\neq 0$):} near infinity, introduce the outgoing hyperboloidal coordinates $\tau = t - r_* - L/r$ and $\phi_h = \phi - \phi_*$ with a fixed constant $L > a^2/2$. In the compactified radial coordinate $1/r$ and regular charts on $S^2$, every regular tensor component of the $e^{-i\omega\tau+im\phi_h}$ amplitude (with the appropriate smooth azimuthal action in each chart) satisfies conormal polynomial bounds: there exists a fixed $N_0\in\R$ such that arbitrarily many $r\D_r$ and angular derivatives are $O(r^{N_0})$. In particular, smoothness at $1/r=0$ after multiplication by a fixed power of $1/r$ (finite conformal weight) suffices.
\item \emph{Zero frequency ($\omega=0$):} there exists a stationary asymptotically Cartesian gauge near infinity in which
\[
  h = O_\sym(r^{-1}), \qquad \alpha = O_\sym(r^{-1})
\]
(or $h = O_\sym(r^{-1})$ and $f = O_\sym(r^{-2})$ in the field-strength formulation). Here $u = O_\sym(r^b)$ means that every $k$-th Cartesian spatial derivative of $u$ is $O(r^{b-k})$ for all $k\ge 0$.
\end{itemize}
Horizon-regular ingoing identifications and asymptotically flat identifications may be smoothly matched across a compact radial transition region.
\end{definition}

\begin{figure}[htbp]
\centering
\begin{tikzpicture}[
  >=Stealth,
  font=\footnotesize,
  bnd/.style={very thick, blue!70!black},
  past/.style={thick, dashed, black!45},
  pt/.style={circle, fill=white, draw=black, thick, inner sep=1.6pt},
  corner/.style={circle, fill=red!75!black, draw=red!75!black, inner sep=1.9pt}
]
  \begin{scope}[xshift=0cm]
    \node[font=\small\bfseries] at (0, 2.85) {(a) Exterior conformal diagram};

    \coordinate (B)  at (-2.15, 0);
    \coordinate (ip) at (0, 2.15);
    \coordinate (i0) at (2.15, 0);
    \coordinate (im) at (0, -2.15);

    \fill[blue!5] (B) -- (ip) -- (i0) -- (im) -- cycle;

    \draw[bnd] (B) -- (ip)
      node[pos=0.52, above=2pt, sloped, text=blue!70!black, align=center]
        {$\mathcal{H}^+$ ($r=r_+$)\\[-1pt]\scriptsize smooth across $\mathcal{H}^+$};
    \draw[bnd] (ip) -- (i0)
      node[pos=0.48, above=2pt, sloped, text=blue!70!black, align=center]
        {$\mathcal{I}^+$\\[-1pt]\scriptsize outgoing ($\omega\neq 0$)};

    \draw[past] (B) -- (im) node[midway, below=1pt, sloped, text=black!60] {$\mathcal{H}^-$};
    \draw[past] (im) -- (i0) node[midway, below=1pt, sloped, text=black!60] {$\mathcal{I}^-$};

    \draw[thick, densely dashed, teal!70!black]
      (-1.35, 0.80) .. controls (-0.35, 0.55) and (0.35, 0.55) .. (1.35, 0.80);
    \node[teal!70!black, font=\scriptsize] at (0, 0.25) {hyperboloidal slice $\tau=\mathrm{const}$};

    \node[black!75, font=\scriptsize] at (0, -0.75) {Exterior $r>r_+$};

    \node[pt] at (B) {};
    \node[left=5pt, yshift=-3pt, align=right] at (B) {bifurcation\\[-1pt]sphere};
    \node[pt] at (ip) {};
    \node[above=3pt] at (ip) {$i^+$};
    \node[pt] at (i0) {};
    \node[right=5pt, yshift=-3pt, align=left] at (i0) {$i^0$\\[-1pt]\scriptsize AF ($\omega=0$)};
    \node[pt] at (im) {};
    \node[below=3pt] at (im) {$i^-$};
  \end{scope}

  \begin{scope}[xshift=5.9cm, yshift=-1.35cm]
    \node[font=\small\bfseries] at (2.3, 4.20) {(b) Orbit space $[r_+,\infty)\times[0,\pi]$};

    \fill[blue!5] (0,0) rectangle (4.5, 2.7);
    \shade[left color=blue!5, right color=white] (3.9,0) rectangle (4.7, 2.7);

    \draw[bnd] (0,0) -- (0,2.7);
    \draw[thick, black!80] (0,2.7) -- (4.6,2.7);
    \draw[thick, black!80] (0,0) -- (4.6,0);
    \draw[thick, dotted, black!60] (4.6,0) -- (4.6,2.7);

    \node[rotate=90, above=4pt, text=blue!70!black] at (0, 1.35) {Horizon $r=r_+$};
    \node[above=3pt] at (2.3, 2.7) {North axis $\theta=0$ (spin-regular)};
    \node[below=3pt] at (2.3, 0) {South axis $\theta=\pi$ (spin-regular)};
    \node[rotate=-90, above=3pt, text=black!65] at (4.6, 1.35) {$r\to\infty$};

    \node[black!75, font=\scriptsize, align=center] at (2.35, 1.92)
      {Open orbit rectangle\\$\mathcal{R}=(r_+,\infty)\times(0,\pi)$};
    \draw[->, black!65] (1.65, 1.10) -- (2.60, 1.10) node[right, font=\scriptsize] {$r$};
    \draw[->, black!65] (1.65, 1.10) -- (1.65, 0.42) node[right=2pt, font=\scriptsize] {$\theta$};

    \node[corner] (cn) at (0, 2.7) {};
    \node[corner] (cs) at (0, 0) {};
    \node[red!75!black, font=\scriptsize, align=left] (clbl) at (1.75, -0.95)
      {axis $\cap$ horizon corners (Lemma~\ref{transport})};
    \draw[->, red!75!black, thin] (clbl.west) to[out=180, in=-115] ($(cs)+(-0.04,-0.08)$);
  \end{scope}
\end{tikzpicture}
\caption{Schematic geometry of the subextremal Kerr--Newman exterior ($r>r_+$) and boundary conditions (Definitions~\ref{bc} and~\ref{gbc}). (a)~Conformal diagram of the exterior: admissible perturbations are smooth across the future event horizon $\mathcal{H}^+$, satisfy outgoing conormal polynomial bounds at future null infinity $\mathcal{I}^+$ (in hyperboloidal coordinates $\tau$) for $\omega\neq 0$, and satisfy asymptotically flat symbol bounds $O_\sym(r^{-1})$ near spatial infinity $i^0$ for $\omega=0$. (b)~The orbit space $[r_+,\infty)\times[0,\pi]$: perturbations are regular across both rotation axes $\theta=0,\pi$ and up to the horizon $r=r_+$; the two axis$\cap$horizon corners (red dots) are handled by inhomogeneous Killing transport in Lemma~\ref{transport} (Subsection~\ref{subsec:global_gauge}).}
\label{fig:geometry}
\end{figure}
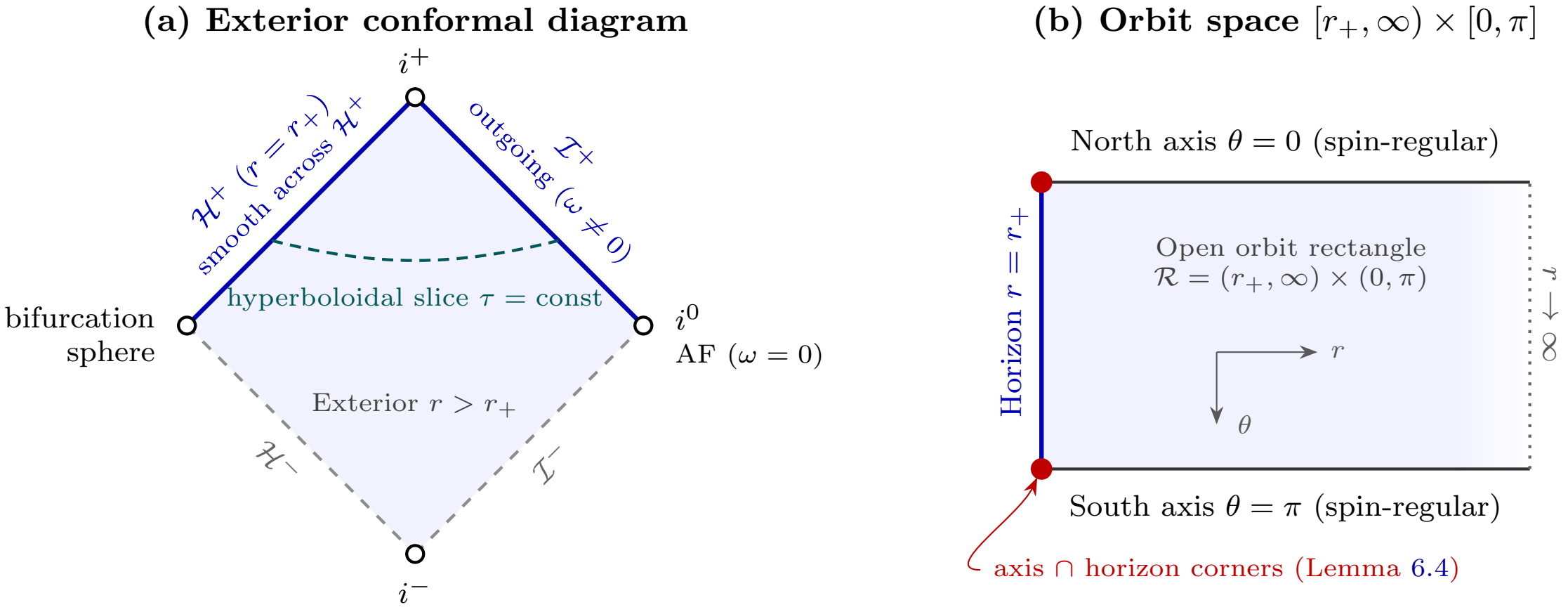

Figure~\ref{fig:geometry} illustrates the spacetime boundaries and the two-dimensional orbit space $(r,\theta)$ where the conditions of Definitions~\ref{bc} and~\ref{gbc} are imposed.

%% file: sec3_results.tex
\section{Main Results}\label{sec:results}

We now give the precise statements of our three main theorems and their combined corollary.

\begin{theorem}[Upper-half-plane exclusion for the coupled spin systems]\label{main}
Let $M>0$, $Q\neq 0$, $a^2+Q^2<M^2$, and $m\in\Z$. If $\nu=\Im\omega>0$, then every outgoing solution (in the sense of Definition~\ref{bc}) of either the positive ($\epsilon=+1$) or negative ($\epsilon=-1$) coupled spin system \eqref{orig} is zero.
\end{theorem}

\begin{theorem}[Nonzero-frequency reconstruction]\label{trec}
Let $(h,\alpha)$ (or $(h,f)$) be a geometric mode solution of the linearized Einstein--Maxwell equations on a subextremal charged Kerr--Newman exterior with $\omega\neq 0$, satisfying Definition~\ref{gbc}. Suppose that both coupled spin systems \eqref{orig} vanish in the phantom gauge. Then the perturbation is pure gauge: there exist a global vector field $X$ (and, in the potential formulation, a global scalar $\lambda$) that are smooth across the future event horizon and the rotation axes, carry the same mode labels $(\omega,m)$, and satisfy $(h,\alpha)=(\Lie_X g,\Lie_X A_{\rm em}+d\lambda)$ (respectively, $(h,f)=(\Lie_X g,\Lie_X F)$).
\end{theorem}

\begin{theorem}[Stationary kernel classification]\label{tstat}
Let $(h,\alpha)$ (or $(h,f)$) be a stationary ($\omega=0$) geometric mode solution of the linearized Einstein--Maxwell equations on a subextremal charged Kerr--Newman exterior satisfying the asymptotically flat decay class of Definition~\ref{gbc}. Modulo smooth global gauge transformations preserving this class, the space of solutions consists precisely of linearized electric Kerr--Newman mass, electric charge, and angular-momentum variations:
\begin{enumerate}[label=(\arabic*)]
\item If $a\neq 0$, the independent spin variation is the axial spin $\delta a$, and all parameter variations are axisymmetric ($m=0$).
\item If $a=0$ (Reissner--Nordstr\"om), the independent spin variation is a vector $\delta\mathbf{J}\in\C^3=\R^3\otimes_{\R}\C$ for complex modes (in $\R^3$ for real perturbations). Its three complex weight spaces have azimuthal numbers $m=0,+1,-1$, one direction at each $m$, while mass and charge variations have $m=0$.
\end{enumerate}
In the field-strength formulation $(h,f)$, one may additionally vary the magnetic charge ($\delta P_{\rm mag}$, $m=0$). Requiring a global perturbing one-form $\alpha$ with $f=d\alpha$ excludes this magnetic-charge direction.
\end{theorem}

\begin{corollary}[Closed-upper-half-plane mode stability]\label{combined}
On a subextremal charged Kerr--Newman black hole exterior ($M>0$, $Q\neq 0$, $a^2+Q^2<M^2$), under the geometric boundary conditions of Definition~\ref{gbc}:
\begin{enumerate}[label=(\arabic*)]
\item Every outgoing mode with $\Im\omega\ge 0$ and $\omega\neq 0$ is pure gauge.
\item Every stationary mode ($\omega=0$) in the asymptotically flat class is pure gauge plus a linearized Kerr--Newman parameter variation as classified in Theorem~\ref{tstat}.
\end{enumerate}
\end{corollary}

\begin{remark}[Role of Hintz's real-axis theorem]
Theorem~\ref{main} is proved directly for $\Im\omega>0$ in Section~\ref{sec:uhp}. Corollary~\ref{combined} combines Theorem~\ref{main} on $\Im\omega>0$ with Hintz's real-axis mode-exclusion theorem \cite{H} on $\Im\omega=0$, using Lemma~\ref{bridge} to pass from geometric data in Definition~\ref{gbc} to both theorems.
\end{remark}

%% file: sec4_uhp.tex
\section{Proof of Theorem~\texorpdfstring{\ref{main}}{3.1}: Upper-Half-Plane Mode Exclusion}\label{sec:uhp}

This section proves Theorem~\ref{main}: for $\nu = \Im\omega > 0$, every outgoing solution of either coupled spin system \eqref{orig} is zero.

Subsection~\ref{subsec:chiral} recalls Hintz's frequency-independent chiral transformation \cite{H} and realizes the angular operator $A(\omega)=A_0+\omega V$ on a fixed Hilbert space $\HH$, establishing its domain and square-domain identities $\Dom(A)=\Dom(A_0)$ and $\Dom(A^2)=\Dom(A_0^2)$ (Lemma~\ref{domain}). Subsection~\ref{subsec:radial} differentiates the coupled first-order radial system to obtain a third-order operator equation $L_r(A)v=0$ without dividing by $R+i\epsilon A$, and establishes horizon smoothness and exponential-type growth bounds in the iterated graph spaces $\Dom(A^k)$ (Lemma~\ref{growth}). Subsection~\ref{subsec:gap} proves nonnegativity of the static angular quadratic form $q_\epsilon$ via a supersymmetric spectral gap of $A_0$ holding whenever $|Q|<M$ (Lemma~\ref{gap}). Subsection~\ref{subsec:laplace} evaluates the radial Fourier--Laplace transform along the ray $\xi=-\omega(x+d)$ ($x>0$) inside $\Im\xi<-\beta\nu$, converting $L_r(A)v=0$ into a second-order operator pencil whose imaginary part after division by $\omega$ is a sum of three nonnegative integrals (Lemmas~\ref{kernel} and~\ref{van}). Finally, Subsection~\ref{subsec:horizon} constructs the one-sided distributional extension across $r=r_+$, resolving the exceptional horizon indicial exponent $\gamma_H=-1$ by a point-supported Fredholm argument.

\subsection{Chiral reduction and the angular Hilbert space}\label{subsec:chiral}
Recall from Table~\ref{tab:notation} the constants
\[
  \beta = \frac{2Q^2}{M^2-Q^2}, \qquad
  d = \beta + 2, \qquad
  b = \frac{2MQ}{M^2-Q^2}, \qquad
  C = \frac{3M}{2Q}, \qquad
  \widetilde K = K - \beta\omega\Delta,
\]
which satisfy the algebraic identities $b^2 = \beta d$, $2bC = 3d$, and $dQ^2 = \beta M^2$. (We distinguish the constant $b$ from the boost weights $b_f$ in Definition~\ref{bc}.) Hintz's change of variables \cite[(3)--(9)]{H} is given by
\[
  y_\pm = \Delta^{1/4+\epsilon}\sqrt{\sin\theta}
  \begin{pmatrix}
    p \pm i\Delta^{-\epsilon/2} q \\
    -2Q\bigl(k_0 \pm i\Delta^{-\epsilon/2} s_0\bigr)
  \end{pmatrix},
  \qquad
  z_+ = \adj(X)\,y_+, \qquad z_- = X^*\,y_-,
\]
where
\[
  X = \begin{pmatrix}
    Q(\sqrt{\Delta}+a\sin\theta)/\chi & -i(M-Q^2/\chi) \\
    i(M-Q^2/\bar\chi) & Q(\sqrt{\Delta}-a\sin\theta)/\bar\chi
  \end{pmatrix},
  \qquad \det X = Q^2 - M^2 \neq 0.
\]
Note that $X$ has no $\omega$-dependence, and every operator in \eqref{orig} is affine in $\omega$. Since Hintz's differential-operator identity \cite[(8)]{H} has the form $D_0+\omega D_1=0$ for all $\omega\in\R$, both $D_0$ and $D_1$ vanish coefficient by coefficient, so $D_0+\omega D_1=0$ holds for every $\omega\in\C$. Thus for $Z = (z_+, z_-)^T$,
\begin{equation}\label{chiral}
  \sqrt{\Delta}\,Z' = (R_0\II + R\JJ + \AAng)Z,
\end{equation}
where the radial scalar functions are
\[
  R_0 = \frac{3\Delta'}{4\sqrt{\Delta}} - i\epsilon\frac{\widetilde K}{\sqrt{\Delta}},
  \qquad
  R = -\epsilon b\omega\Bigl(r - \frac{Q^2}{M}\Bigr) + iC,
\]
and the $4\times 4$ matrix blocks are
\[
  \II = \begin{pmatrix} 0 & I \\ I & 0 \end{pmatrix}, \qquad
  \JJ = \begin{pmatrix} 0 & -J \\ J & 0 \end{pmatrix}, \qquad
  J = \begin{pmatrix} 0 & -1 \\ 1 & 0 \end{pmatrix}, \qquad
  \AAng = \begin{pmatrix} i\D_\theta & i\Theta \\ -i\Theta & -i\D_\theta \end{pmatrix},
\]
with $\Theta = \bigl(\begin{smallmatrix} \Theta_0 & \Theta_1 \\ \Theta_1 & -\Theta_0 \end{smallmatrix}\bigr)$, $T = \tfrac{3}{2}\cot\theta + \epsilon m\csc\theta$, and
\[
  \Theta_0 = T - \epsilon a(1+\beta)\omega\sin\theta, \qquad
  \Theta_1 = -C - \epsilon ab\omega\cos\theta.
\]

Because $\AAng$ anticommutes with both $\II$ and $\JJ$, it commutes with $\SSS = \II\JJ$, whose eigenvalues are $\pm i$. Define the fixed angular Hilbert space
\[
  \HH = L^2\bigl((0,\pi), d\theta; \ker(\SSS - i)\bigr),
\]
with inner product $\ip{\cdot}{\cdot}$ linear in its first argument. In the orthonormal basis of $\ker(\SSS-i)$ proportional to $(i,1,0,0)^T$ and $(0,0,-i,1)^T$, the restriction $A = A(\omega) = \AAng|_{\HH}$ decomposes as $A(\omega) = A_0 + \omega V$, where
\begin{equation}\label{angular}
\begin{split}
  A_0 &= i\sigma_z\D_\theta + T\sigma_y - C\sigma_x, \qquad
  V = v_y\sigma_y + v_x\sigma_x, \\
  v_y &= -\epsilon a(1+\beta)\sin\theta, \qquad
  v_x = -\epsilon ab\cos\theta, \qquad
  V^2 = a^2(b^2 + \sin^2\theta)I.
\end{split}
\end{equation}
Here $\sigma_x, \sigma_y, \sigma_z$ are the standard Pauli matrices, with $(\sigma_y)_{12} = -i$, and the formula for $V^2$ uses $(1+\beta)^2 - b^2 = 1$.

Before manipulating $A(\omega)$ and $A(\omega)^2$ in integration-by-parts identities, we establish their exact domains. The key structural fact is that the anticommutator $\{A_0, V\}$ is bounded and Hermitian despite the $\cot\theta$ and $\csc\theta$ singularities of $T$.

\begin{lemma}[Angular operator domains and square identity]\label{domain}
On $C_c^\infty((0,\pi);\C^2)$, the static operator $A_0$ is essentially self-adjoint with compact resolvent, and its self-adjoint domain $\Dom(A_0)$ coincides with its maximal distributional domain. Moreover, for every $\omega\in\C$:
\begin{enumerate}[label=(\arabic*)]
\item $\Dom(A) = \Dom(A^*) = \Dom(A_0)$ and $A(\omega)^* = A_0 + \bar\omega V = A(\bar\omega)$;
\item $\Dom(A^2) = \Dom(A_0^2)$ with equivalent graph norms, and on $\Dom(A_0^2)$,
\[
  A^2 = A_0^2 + \omega B + \omega^2 V^2, \qquad
  B = i\sigma_z V' + 2(Tv_y - Cv_x)I,
\]
where both $B$ and $V^2$ are bounded Hermitian operators on $\HH$.
\end{enumerate}
\end{lemma}
\begin{proof}
\emph{Step 1 (Endpoint behavior and essential self-adjointness).}
The first assertion also follows from \cite[Lemma~1]{H}; we give a direct endpoint proof. In the $\sigma_x$-eigenbasis $e_\pm = 2^{-1/2}(1,\pm 1)^T$, the operator $A_0 + C\sigma_x$ maps $f e_\pm$ to $i(f' \mp T f)e_\mp$. Near either endpoint $\theta=0$ or $\theta=\pi$, in the local distance coordinate $q$, each component of an element in the maximal distributional domain satisfies
\[
  f' - \frac{\gamma}{q} f = h,
\]
where $h\in L^2$ is bounded by the local graph norm (absorbing the bounded remainder of $T - \gamma/q$ into $h$) and $\gamma = \pm(\tfrac{3}{2} \pm \epsilon m)$ is a nonzero half-integer.
\begin{itemize}[leftmargin=1.8em]
\item If $\gamma \le -1/2$, the homogeneous solution $q^\gamma$ is not in $L^2$, so $f(q) = q^\gamma \int_0^q t^{-\gamma} h(t)\,dt$; Cauchy--Schwarz gives $|f(q)| = O(\sqrt{q})\|h\|_{L^2}$.
\item If $\gamma \ge 1/2$, integrating from a fixed interior point $q_0$ and including the homogeneous term (whose interior trace is controlled by the local $H^1$ bound for this first-order equation) gives $|f(q)| = O\bigl(\sqrt{q}(1+|\log q|)^{1/2}\bigr)$ times the graph norm via Cauchy--Schwarz.
\end{itemize}
In both cases $f(q)\to 0$ as $q\to 0$, so the Green boundary form of any two maximal-domain elements vanishes at both endpoints. Thus the maximal operator (the adjoint of the compactly supported minimal operator) is symmetric and equals the minimal closure, proving essential self-adjointness. The same pointwise bounds imply that the $L^2$ tails near $0$ and $\pi$ are uniformly small on the unit ball of the graph norm, which combined with interior $H^1$ compactness yields compact graph embedding and hence compact resolvent.

Notice that even at the critical azimuthal cases ($\epsilon m=-2$ at $\theta=0$ or $\epsilon m=+2$ at $\theta=\pi$), where the formal scalar square on $e_-$ has inverse-square potential $-1/(4q^2)+O(1)$ with two $L^2$ behaviors $\sqrt q$ and $\sqrt q\log q$, the first-order maximal domain automatically selects the regular branch: $\sqrt q\log q$ maps to $O(q^{-1/2})\notin L^2$ under the first-order operator, whereas both $\gamma=\pm 1/2$ are covered by the first-order estimates above.

\emph{Step 2 (Operator domains and square identity).}
Since $V$ is bounded and Hermitian on $\HH$, $\Dom(A)=\Dom(A^*)=\Dom(A_0)$ and $A^* = A_0 + \bar\omega V$. On the core $C_c^\infty((0,\pi);\C^2)$, the anticommutation $\{\sigma_z, V\}=0$ gives $\{A_0, V\} = B = i\sigma_z V' + 2(Tv_y - Cv_x)I$. The potentially singular product $Tv_y$ is in fact smooth and bounded across both poles because $T\sin\theta = \tfrac{3}{2}\cos\theta + \epsilon m$, and $i\sigma_z V'$ is bounded and Hermitian (as $\sigma_z$ and $V'$ are Hermitian and anticommute). Thus $B$ is bounded and Hermitian. For $f$ in the core, $A_0 V f = B f - V A_0 f$; approximating an arbitrary $f\in\Dom(A_0)$ in graph norm shows that $V$ maps $\Dom(A_0)$ boundedly into $\Dom(A_0)$. Consequently, for $f\in\Dom(A_0)$ we have $Af\in\Dom(A_0)$ if and only if $A_0 f\in\Dom(A_0)$, giving $\Dom(A^2)=\Dom(A_0^2)$. Expanding $A^2 = (A_0+\omega V)^2$ yields the stated identity and the equivalence of the graph norms of $A^2$ and $A_0^2$.
\end{proof}

\subsection{The radial system without division and growth bounds}\label{subsec:radial}
Every $Z\in L^2((0,\pi);\C^4)$ decomposes uniquely as
\[
  Z = (1+\II)z_1 - i(1-\II)z_2, \qquad z_1, z_2 \in \HH,
\]
since the two $\SSS$-eigenspaces determine $z_1 - iz_2$ and $\II(z_1+iz_2)$. Under this identification, $\II$ acts as $\operatorname{diag}(1,-1)$, $\JJ$ swaps the two components, and $\AAng$ maps $(z_1, z_2)$ to $(-iAz_2, iAz_1)$. The chiral system \eqref{chiral} therefore becomes the coupled $\HH$-valued radial system
\begin{equation}\label{zr}
  \sqrt{\Delta}\,z_1' = R_0 z_1 + (R - iA)z_2, \qquad
  \sqrt{\Delta}\,z_2' = -R_0 z_2 + (R + iA)z_1,
\end{equation}
as an operator-valued radial system in $\HH$ (compare \cite[(11)]{H}).

To normalize the fields at the horizon, define
\[
  (w, w_\sharp) = H^{-1} e^{i\beta\omega r}
  \begin{cases}
    (\Delta^{3/4} z_2, \Delta^{1/4} z_1), & \epsilon = +1, \\
    (\Delta^{-3/4} z_1, \Delta^{-5/4} z_2), & \epsilon = -1.
  \end{cases}
\]
Because $1\pm\II$ select $z_+ \pm z_-$, splitting $\adj(X)$ and $X^*$ into their $\sqrt{\Delta}$ and smooth parts as in \cite[(9)]{H} shows that Definition~\ref{bc}(1) implies
\[
  H^{-1}(z_1, z_2) \in
  \begin{cases}
    (\Delta^{-1/4} C^\infty, \Delta^{-3/4} C^\infty), & \epsilon = +1, \\
    (\Delta^{3/4} C^\infty, \Delta^{5/4} C^\infty), & \epsilon = -1
  \end{cases}
\]
with values in $\HH$ up to $r = r_+$. Hence $(w, w_\sharp)$ are smooth up to $r_+$ in $\HH$. Using the logarithmic derivative identity
\[
  \frac{R_0}{\sqrt{\Delta}} = \bigl(\log(\Delta^{3/4} H^{-\epsilon} e^{i\epsilon\beta\omega r})\bigr)',
\]
system \eqref{zr} takes the form
\begin{equation}\label{ww}
  w' = (R + i\epsilon A)w_\sharp, \qquad
  \Delta w_\sharp' + h w_\sharp = (R - i\epsilon A)w, \qquad
  h = \frac{1-3\epsilon}{2}\Delta' + 2i\widetilde K.
\end{equation}

Next, introduce the Laplace-transform variables $(v,u)$ by setting
\begin{gather*}
  j = \frac{1+3\epsilon}{2}\Delta' - 2i\widetilde K, \qquad
  g = \Delta^{-(1+3\epsilon)/2} H^2 e^{-2i\beta\omega r}, \\
  v = gw, \qquad u = \Delta g w_\sharp, \qquad
  T_r = \Delta\D_r + j.
\end{gather*}
Since $\Delta g'/g = -j$ and $h+j = \Delta'$, system \eqref{ww} transforms cleanly into
\begin{equation}\label{vu}
  T_r v = (R + i\epsilon A)u, \qquad u' = (R - i\epsilon A)v.
\end{equation}
Differentiating the first equation of \eqref{vu} twice in $r$, substituting the second equation, and using $R'' = 0$ eliminates $u$ directly:
\begin{equation}\label{third}
  L_r(A)v = 0, \qquad
  L_r(\lambda) = \D_r^2 T_r - (R^2 + \lambda^2)\D_r - (3R - i\epsilon\lambda)R'.
\end{equation}

\begin{lemma}[Horizon smoothness and exponential type at infinity]\label{growth}
For any outgoing solution of \eqref{orig} with $\nu = \Im\omega > 0$:
\begin{enumerate}[label=(\arabic*)]
\item The fields $w, w_\sharp$ are smooth up to the horizon $r=r_+$ with values in $\Dom(A^k)$ for every integer $k\ge 0$.
\item At infinity ($r\ge 2r_+$), every fixed radial derivative $\D_r^j u, \D_r^j v$ is bounded in $\Dom(A^k)$ by $C_{jk}\, e^{\beta\nu r}(1+r)^{N_{jk}}$ for suitable constants $C_{jk}, N_{jk}$.
\end{enumerate}
\end{lemma}
\begin{proof}
For (1), system \eqref{ww} expresses $Aw$ and $Aw_\sharp$ algebraically in terms of $w, w_\sharp, w', w_\sharp'$ with coefficients smooth up to $r_+$. Differentiating \eqref{ww} repeatedly in $r$ and using $[\D_r, A]=0$ expresses $A^k \D_r^j (w, w_\sharp)$ in terms of ordinary radial derivatives. By Lemma~\ref{domain}, the maximal distributional domain of $A$ equals its closed domain $\Dom(A_0)$, so closedness yields membership and smoothness in the iterated graph norm $\Dom(A^k)$ up to $r_+$.

For (2), note that $r_* = r + 2M\log r + O(1)$ and $\phi_* = O(1)$ as $r\to\infty$. In the outgoing hyperboloidal chart $\tau = t - r_* - L/r$, $\phi_h = \phi - \phi_*$ with $L > a^2/2$, the slices of constant $\tau$ are spacelike near infinity: in signature $(+---)$,
\[
  \Sigma g^{-1}(d\tau, d\tau) = 2L\Bigl(1 + \frac{a^2}{r^2}\Bigr) - a^2\sin^2\theta - \frac{\Delta L^2}{r^4} > 0
\]
for large $r$. The $(\tau,\phi_h)$-amplitude of a mode $e^{-i\omega t+im\phi}f$ is $e^{-i\omega L/r}Hf$. Thus smoothness at $1/r=0$ after multiplication by any fixed power of $1/r$ implies the conormal polynomial bound of Definition~\ref{bc}(2), since $r\D_r = -(1/r)\D_{1/r}$.

In the definitions of $v$ and $u$, the phases combine to $g H^{-1} e^{i\beta\omega r} = \Delta^{-(1+3\epsilon)/2} e^{-i\beta\omega r} H$. On a finite cover by regular sphere charts the suprema of the weighted amplitudes and their radial conormal derivatives are uniformly bounded by Definition~\ref{bc}(2); for weighted smooth data this follows from compactness of the closed radial collar times the sphere. The changes from the regular polar spin frames to angular amplitudes have modulus one and do not affect radial derivatives. The remaining matrix multipliers (including $\sqrt{\sin\theta}$, powers of $\Delta$, and $X$) and their radial derivatives are polynomially bounded uniformly in $\theta$. Thus, using $d\theta$ in $\HH$,
\[
 \|\D_r^j v(r)\|_{\HH}\le\sqrt{\pi}\sup_{0<\theta<\pi}
       |\D_r^j v(r,\theta)|\le C_j e^{\beta\nu r}(1+r)^{N_j},
\]
and likewise for $u$. Finally, expressing $Au$ and $Av$ via \eqref{vu} is algebraic in the radial coefficients, and iterating or differentiating in $r$ increases only the polynomial exponent, giving the bound in every $\Dom(A^k)$.
\end{proof}

\subsection{Spectral gap of the static angular operator}\label{subsec:gap}
A key ingredient in the positive identity \eqref{pos} is the nonnegativity of the static angular quadratic form $q_\epsilon(f;t)$ for $t\ge d$. This is the exact point in the proof of Theorem~\ref{main} where the subextremal charge condition $|Q| < M$ enters.

\begin{lemma}[Static angular form and spectral gap]\label{gap}
For every $t \ge d$ and every $f \in \Dom(A_0)$,
\begin{equation}\label{qeps}
  q_\epsilon(f;t) := \|A_0 f\|^2 - C^2 \|f\|^2 + \frac{b}{t}\ip{(\epsilon C - A_0)f}{f} \ge 0.
\end{equation}
\end{lemma}
\begin{proof}
\emph{Step 1 (Supersymmetric lower bound on $L_0$).}
Set $L_0 = A_0 + C\sigma_x$. Because $L_0$ anticommutes with $\sigma_x$ on $C_c^\infty((0,\pi);\C^2)$ and hence on $\Dom(A_0)$ by closure, we have $A_0^2 = L_0^2 + C^2$ on $\Dom(A_0^2) = \Dom(L_0^2)$. For $T_j = j\cot\theta + \epsilon m\csc\theta$, a direct differentiation gives the supersymmetric factorization identity
\[
  T_j^2 - T_j' = T_{j+1}^2 + T_{j+1}' + (2j+1).
\]
Integrating by parts on $C_c^\infty(0,\pi)$ therefore yields
\[
  \|(\D_\theta + T_j)h\|^2 = \|(\D_\theta - T_{j+1})h\|^2 + (2j+1)\|h\|^2.
\]
Taking $j=3/2$ and recalling that $L_0(h e_-) = i(h' + T h)e_+$ in the $\sigma_x$-eigenbasis $e_\pm = 2^{-1/2}(1,\pm 1)^T$, we obtain $\|L_0(h e_-)\|^2 \ge 4\|h\|^2$. By Lemma~\ref{domain} compactly supported smooth sections are dense in $\Dom(A_0)$ for $\|f\|+\|A_0f\|$, equivalently the $L_0$ graph norm. For $\Pi_\pm=(I\pm\sigma_x)/2$, $L_0\Pi_-=\Pi_+L_0$ on the core, so projecting a core approximant preserves graph convergence. The inequality passes to $\Pi_- f$, including at the critical endpoints.

\emph{Step 2 (Spectral dichotomy for $A_0$).}
Now let $f\in\Dom(A_0)$ be an eigenvector of the self-adjoint, compact-resolvent operator $A_0$ with eigenvalue $\mu\in\R$. Then $L_0^2 f = (\mu^2 - C^2)f$. Since $L_0^2$ commutes with $\sigma_x$, we may project onto $e_-$:
\begin{itemize}[leftmargin=1.8em]
\item If the $e_-$-component of $f$ is nonzero, pairing with it gives $\mu^2 - C^2 \ge 4$, i.e., $|\mu| \ge \sqrt{C^2 + 4}$.
\item If the $e_-$-component of $f$ vanishes, then $f = h e_+$ and the $e_+$-component of $A_0 f = \mu f$ reads $-C h = \mu h$, forcing the unpaired eigenvalue $\mu = -C$ (which occurs when $|m|\le 1$, where $\sin^{3/2}\theta \tan^{\epsilon m}(\theta/2) \in L^2$); in particular, $\mu = +C$ does not lie in the spectrum of $A_0$.
\end{itemize}

\emph{Step 3 (Positivity of the quadratic-form polynomial).}
Suppose first that $Q > 0$, so $C = 3M/(2Q) > 0$ and $0 < b/t \le b/d = Q/M$. Then every eigenvalue $\mu$ of $A_0$ satisfies either $\mu \le -C$ or $\mu \ge \sqrt{C^2+4}$. Because $|Q| < M$,
\[
  \Bigl(C + \frac{Q}{M}\Bigr)^2 - C^2 = 2C\frac{Q}{M} + \frac{Q^2}{M^2} = 3 + \frac{Q^2}{M^2} < 4,
\]
and therefore $\sqrt{C^2+4} > C + Q/M \ge C + b/t$. For $\epsilon = -1$ the quadratic form polynomial is
\[
  \mu^2 - C^2 - \frac{b}{t}(\mu + C) = (\mu + C)\Bigl(\mu - C - \frac{b}{t}\Bigr),
\]
and for $\epsilon = +1$ it is
\[
  \mu^2 - C^2 + \frac{b}{t}(C - \mu) = (\mu - C)\Bigl(\mu + C - \frac{b}{t}\Bigr).
\]
Both polynomials are nonnegative on $(-\infty, -C] \cup [C + Q/M, \infty)$. When $Q < 0$, reversing the signs of $\mu, C, b$ leaves both the spectral alternative and the polynomial values unchanged. Applying the spectral theorem to $A_0$ yields $q_\epsilon(f;t)\ge 0$.
\end{proof}

In fact, Jacobi polynomial conjugation identifies the complete spectrum of $A_0$ on $\Dom(A_0)$ explicitly as $\{\pm\sqrt{C^2+(l-1)(l+2)}: l\ge\max(2,|m|)\}$, together with the unpaired level $\mu=-C$ when $|m|\le 1$ (see Appendix~\ref{app:a0_spec}). Figure~\ref{fig:spectrum} plots these branches and the spectral margin $\Delta_{\rm gap} = \sqrt{C^2+4} - (|C| + |Q|/M)$, which closes linearly as $\frac{2}{5}(1-|Q|/M)$ as $|Q|/M\to 1^-$.

\begin{figure}[htbp]
\centering
\includegraphics[width=\textwidth]{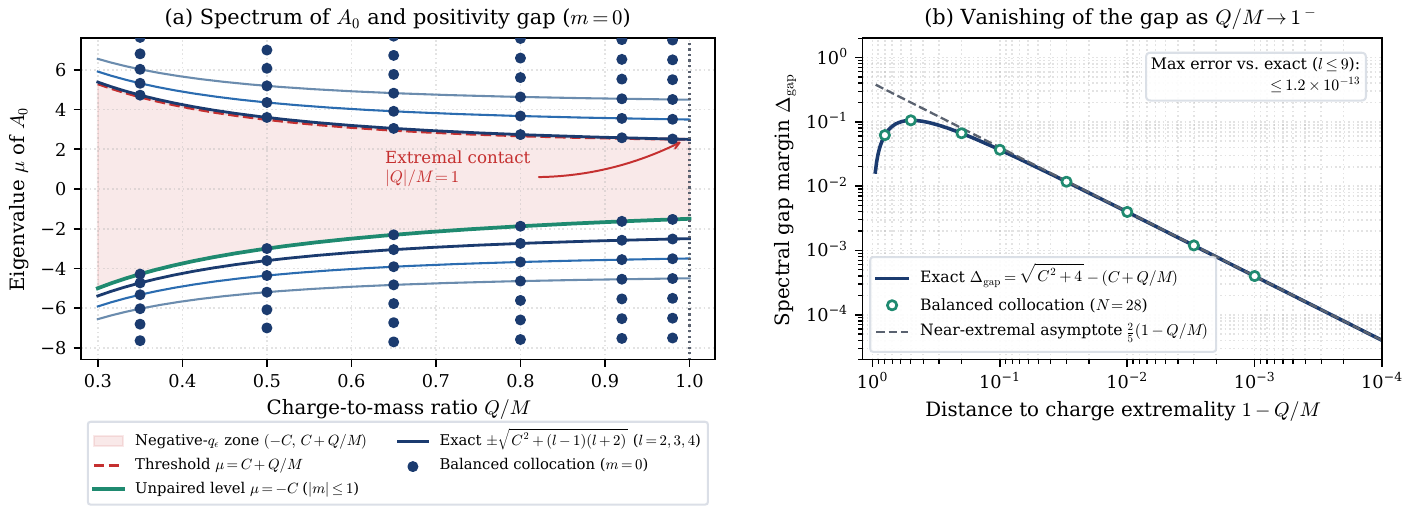}
\caption{Spectrum of the static angular operator $A_0$ ($m=0$, $\epsilon=+1$). (a)~Exact branches $\pm\sqrt{C^2+(l-1)(l+2)}$ and the unpaired level $\mu=-C$ versus $Q/M$, overlaid with Chebyshev--Gauss--Lobatto collocation points. The shaded band $(-C, C+Q/M)$ marks where the quadratic-form polynomial of $q_\epsilon$ turns negative; every eigenvalue lies outside it for $|Q|<M$. (b)~Log--log decay of the gap $\Delta_{\rm gap} = \sqrt{C^2+4} - (C+Q/M)$ as $Q/M \to 1^-$, matching $\frac{2}{5}(1-Q/M)$.}
\label{fig:spectrum}
\end{figure}

\subsection{Radial Laplace transform and the positive identity}\label{subsec:laplace}
We now apply a Whiting-type radial Laplace transform to distributional solutions $(v,u)$ of \eqref{vu} supported in $[r_+,\infty)$. (The construction of these extensions from exterior solutions is carried out in Subsection~\ref{subsec:horizon}.) We say that a distribution supported in $[r_+,\infty)$ has a \emph{smooth tail of exponential type $\beta\nu$} if on $[2r_+,\infty)$ it is smooth and satisfies the bounds of Lemma~\ref{growth}(2) through angular order $k=2$.

\begin{lemma}[Kernel identity]\label{kernel}
For $x > 0$, set $t_x = x + d$ and $y = x + 2 = t_x - \beta$, and define
\[
  E = e^{i\omega t_x r}, \qquad G = e^{-iM\omega x}\, x^{-2iM\omega}, \qquad
  P = \frac{x}{t_x y^{3\epsilon - 1}}, \qquad W = \frac{1}{t_x y^{3\epsilon}},
\]
\[
  F = \frac{M^2 y^3}{x} - Q^2 y^2 - a^2 t_x (x - \beta),
\]
and the second-order differential operator in $x$,
\[
  L_x(\lambda) = \D_x P \D_x + W\left[\omega^2 F - 2am t_x \omega - \lambda^2 + C^2 + \frac{b}{t_x}(\lambda - \epsilon C)\right].
\]
For any indeterminate $\lambda$, with $L_r(\lambda)^{\rm t}$ denoting the formal bilinear transpose of \eqref{third} in $r$ alone,
\begin{equation}\label{eq:kernel_id}
  \frac{L_x(\lambda)(GE)}{WGE} = -\frac{L_r(\lambda)^{\rm t} E}{i\omega t_x E}.
\end{equation}
\end{lemma}
\begin{proof}
This is a direct polynomial identity in $(r,\omega,\lambda)$ using $b^2 = \beta d$, $2bC = 3d$, $dQ^2 = \beta M^2$, and $y = t_x - \beta$; the complete calculation is given in Appendix~\ref{app:algebra}.
\end{proof}

\begin{lemma}[Transform vanishing]\label{van}
Suppose $(v,u)$ solves \eqref{vu} distributionally on $\R$ with support in $[r_+,\infty)$, has a smooth tail of exponential type $\beta\nu$, and has finite distributional order with values in $\Dom(A^2)$ locally near $r_+$. Then $v = u = 0$.
\end{lemma}
\begin{proof}
\emph{Step 1 (Holomorphy and the operator-pencil ODE).}
Define the Fourier--Laplace transform $\hat v(\xi) = \ip{v}{e^{-i\xi r}}_r$ via the linear distributional pairing in $r$. On the open half-plane $\Im\xi < -\beta\nu$, the smooth tail integral converges locally uniformly in the $\Dom(A^2)=\Dom(A_0^2)$ graph norm even after inserting arbitrary powers of $r$, while the compactly supported part near $r_+$ pairs directly with a cutoff exponential. Hence $\hat v(\xi)$ is holomorphic in $\Im\xi < -\beta\nu$ with values in $\Dom(A^2)$.

For $x > 0$, the ray $\xi = -\omega t_x = -\omega(x+d)$ has $\Im\xi = -\nu(x+\beta+2) \le -(\beta+2)\nu < -\beta\nu$, so the entire ray (including its endpoint $x=0$) lies strictly inside the half-plane of holomorphy. Define
\[
  U(x) = G(x)\,\hat v(-\omega t_x), \qquad x > 0.
\]
Since \eqref{eq:kernel_id} is a polynomial identity of degree $2$ in $\lambda$, substituting $\lambda = A$ and applying the radial distributional pairing to $L_r(A)v = 0$ (justified on the exponential tail by cutting off at $r=R_0\to\infty$, since $(t_x-\beta)\nu \ge 2\nu > 0$) yields the operator-pencil ODE
\begin{equation}\label{pencil}
  (P U')' + W\left[\omega^2 F - 2am t_x \omega - A^2 + C^2 + \frac{b}{t_x}(A - \epsilon C)\right]U = 0.
\end{equation}

\emph{Step 2 (Endpoint decay).}
We verify the boundary decay of $U$ at both endpoints in the $\Dom(A_0^2)$ graph norm:
\begin{itemize}[leftmargin=1.8em]
\item \emph{As $x\to 0^+$:} holomorphy of $\hat v(-\omega t_x)$ at $x=0$ and $|G(x)| = e^{M\nu x} x^{2M\nu}$ give $U(x) = O(x^{2M\nu})$ and $U'(x) = O(x^{2M\nu - 1})$.
\item \emph{As $x\to\infty$:} by subextremality, $r_+ > M$. Fix $0 < \delta < r_+ - M$. Test the compactly supported part of $v$ using a smooth cutoff supported in $r > M + \delta$ and its finite distributional order, and test the smooth tail using the bound $e^{-(t_x-\beta)\nu r}(1+r)^N$ on $r > M+\delta$. The factor $G(x)$ costs $e^{M\nu x}$ times a power of $x$, leaving exponential decay of at least $e^{-\delta\nu x}$ times a polynomial in $x$. Differentiating in $x$ inserts at most one additional power of $r$ apart from $G'/G$.
\end{itemize}
In particular, since $P(x) = O(x)$ as $x\to 0^+$ and $P(x) = O(x^{1-3\epsilon})$ as $x\to\infty$, we have $P(x)\ip{U'(x)}{U(x)} \to 0$ at both ends $x\to 0^+$ and $x\to\infty$.

\emph{Step 3 (Positive integral identity and vanishing).}
Now take the $\HH$ inner product of \eqref{pencil} with $U(x)$, integrate over $x\in(0,\infty)$, and integrate the kinetic term by parts. Because $U(x)\in\Dom(A^2)=\Dom(A_0^2)$ and $A_0$ is self-adjoint, $\ip{A_0^2 U}{U} = \|A_0 U\|^2$ with no boundary terms in $\theta$. Expanding $A^2 = A_0^2 + \omega B + \omega^2 V^2$ by Lemma~\ref{domain}, the potential in \eqref{pencil} groups by powers of $\omega$ as
\[
  \omega^2(F - V^2) + \omega\Bigl(-2am t_x I - B + \frac{b}{t_x}V\Bigr)
  + \Bigl(-A_0^2 + C^2 + \frac{b}{t_x}(A_0 - \epsilon C)\Bigr).
\]
Here the coefficient of $\omega$ is a bounded Hermitian operator on $\HH$, so its expectation value in $U(x)$ is real; the constant-in-$\omega$ term pairs to $-q_\epsilon(U;t_x)$ (also real); and the $\omega^2$-coefficient $F-V^2$ is Hermitian (real). Dividing the integrated identity by $\omega$, taking the imaginary part (using $\Im(\omega) = \nu$ and $\Im(-1/\omega) = \nu/|\omega|^2$), and multiplying by $|\omega|^2/\nu$ eliminates the linear-in-$\omega$ term completely and yields
\begin{equation}\label{pos}
  0 = \int_0^\infty \Bigl(P\|U'\|^2 + W\,q_\epsilon(U;t_x)
      + W|\omega|^2\ip{(F-V^2)U}{U}\Bigr)\,dx.
\end{equation}
All integrals in \eqref{pos} converge absolutely: near $x=0$, $P=O(x)$, $W=O(1)$, $F=O(x^{-1})$, so the integrand is at worst $O(x^{4M\nu - 1})$, which is integrable since $4M\nu > 0$; at infinity the integrand decays exponentially.

Every term in \eqref{pos} is nonnegative: $P(x) > 0$ and $W(x) > 0$ for all $x>0$; $q_\epsilon(U;t_x)\ge 0$ by Lemma~\ref{gap} (since $t_x > d$); and using $t_x(x-\beta) = x^2 + 2x - b^2$ together with $V^2 = a^2(b^2+\sin^2\theta)I$, we obtain the strictly positive expansion
\begin{align*}
  F - V^2 &= (M^2 - Q^2 - a^2)x^2 + (6M^2 - 4Q^2 - 2a^2)x \\
          &\quad + (12M^2 - 4Q^2 - a^2\sin^2\theta) + \frac{8M^2}{x} > 0,
\end{align*}
by subextremality $a^2 + Q^2 < M^2$. Hence $U(x) = 0$ for all $x > 0$.

Applying any bounded linear functional $\ell\in\HH^*$ to the holomorphic function $\hat v(\xi)$, the identity theorem gives $\hat v(\xi) = 0$ throughout the open half-plane $\Im\xi < -\beta\nu$. Along any horizontal line $\Im\xi = -\sigma < -\beta\nu$, the exponentially damped distribution $e^{-\sigma r} v$ is tempered and has zero Fourier transform, so $v = 0$. Equation \eqref{vu} then gives $u' = 0$, and support in $[r_+,\infty)$ forces $u = 0$.
\end{proof}

\begin{figure}[htbp]
\centering
\includegraphics[width=\textwidth]{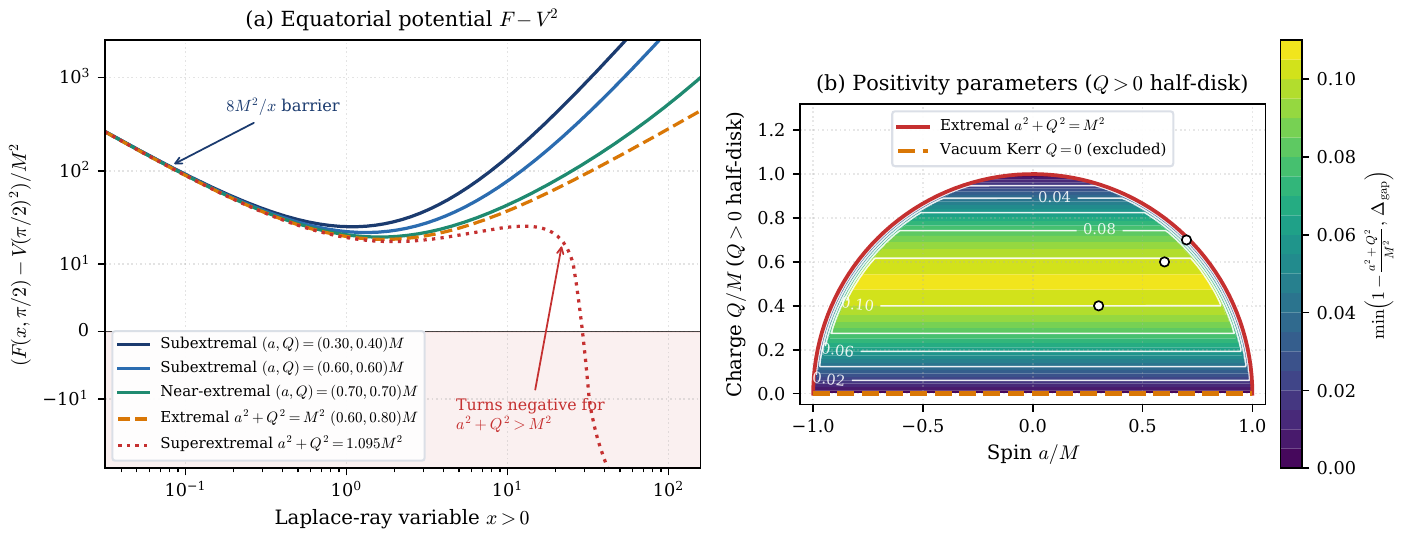}
\caption{Algebraic positivity ingredients in \eqref{pos}. (a)~Equatorial potential $(F(x,\pi/2) - V(\pi/2)^2)/M^2$ along the Laplace ray $x>0$: for subextremal parameters ($a^2+Q^2<M^2$), the $8M^2/x$ behavior near $x=0$ and positive $(M^2-Q^2-a^2)x^2$ growth at large $x$ keep $F-V^2>0$; for superextremal parameters ($a^2+Q^2>M^2$, dotted crimson), the quadratic coefficient turns negative. (b)~Contour plot of $\min\bigl(1-(a^2+Q^2)/M^2,\,\Delta_{\rm gap}(Q/M)\bigr)$ on the charged subextremal half-disk ($Q>0$), showing how the two positivity margins vanish along the extremal semicircle $a^2+Q^2=M^2$ and the vacuum Kerr boundary $Q=0$ (Section~\ref{sec:scope}).}
\label{fig:positivity}
\end{figure}

Figure~\ref{fig:positivity} illustrates the algebraic potential $F - V^2$ in \eqref{pos} across subextremal, extremal, and superextremal parameters, together with the parameter-space margin $\min\bigl(1-(a^2+Q^2)/M^2,\,\Delta_{\rm gap}\bigr)$ over the charged subextremal half-disk.

\subsection{Horizon extension and completion of the proof of Theorem~\texorpdfstring{\ref{main}}{3.1}}\label{subsec:horizon}
To apply Lemma~\ref{van} to an outgoing exterior solution $(v,u)$ of \eqref{vu}, we must extend $(v,u)$ to a distributional solution on $\R$ supported in $[r_+,\infty)$.

Set $\rho = r - r_+$. Direct integration of $g'/g = -j/\Delta$ near $r=r_+$ gives $g = \rho^{\gamma_H} G_0$ with $G_0$ smooth and nonvanishing near $\rho=0$, where the horizon indicial exponent is
\[
  \gamma_H = -\frac{1+3\epsilon}{2} + \frac{2iK(r_+)}{\Delta'(r_+)}.
\]
Because $\Im K(r_+) = -(r_+^2+a^2)\nu$, subextremality ($\Delta'(r_+)>0$) and $\nu > 0$ give
\[
  \Re\gamma_H = -\frac{1+3\epsilon}{2} + \frac{2(r_+^2+a^2)\nu}{\Delta'(r_+)} > -2.
\]
By Lemma~\ref{growth}(1), on $\rho > 0$ we have $v = \rho^{\gamma_H} v_0$ and $u = \rho^{\gamma_H+1} u_0$, where $v_0, u_0$ are smooth up to $\rho=0$ with values in $\Dom(A^k)$ for every $k\ge 0$. Because $\Re\gamma_H > -2$, the sole negative integer value that $\gamma_H$ can take is $\gamma_H = -1$ (which occurs for $\epsilon=+1$ when $\Re\omega = am/(r_+^2+a^2)$ and $2(r_+^2+a^2)\nu = \Delta'(r_+)$).

\paragraph{Case 1: Generic exponent $\gamma_H \neq -1$.}
Extend $v, u$ to $\R$ by $\rho_+^{\gamma_H} v_0$ and $\rho_+^{\gamma_H+1} u_0$. Because $\Re(\gamma_H+1) > -1$, the distribution $\rho_+^{\gamma_H+1}$ is locally integrable; when $\Re\gamma_H \le -1$ (with $\gamma_H\neq -1$), we define the homogeneous distribution $\rho_+^{\gamma_H} := \D_\rho(\rho_+^{\gamma_H+1})/(\gamma_H+1)$. The three distributional identities
\[
  \D_\rho \rho_+^{\gamma_H+1} = (\gamma_H+1)\rho_+^{\gamma_H}, \qquad
  \rho\D_\rho \rho_+^{\gamma_H} = \gamma_H\rho_+^{\gamma_H}, \qquad
  \rho\,\rho_+^{\gamma_H} = \rho_+^{\gamma_H+1}
\]
hold for all $\gamma_H \neq -1$ with $\Re\gamma_H > -2$, including nonnegative integers. Because $\Delta$ is divisible by $\rho$, substituting these extensions into \eqref{vu} (expanding $v_0, u_0$ in Taylor series at $\rho=0$ with smooth remainders) leaves powers of $\rho_+$ times smooth functions that vanish on $\rho > 0$ and hence have all jets zero at $\rho=0$. Thus the extended pair solves \eqref{vu} distributionally on $\R$ with support in $[r_+,\infty)$, and Lemma~\ref{van} gives $v = u = 0$.

\paragraph{Case 2: Exceptional exponent $\gamma_H = -1$.}
When $\gamma_H = -1$, the formula $\D_\rho(\rho_+^{\gamma_H+1})/(\gamma_H+1)$ breaks down, and a Dirac mass $\delta_{r_+}$ can enter the distributional equations. Define the horizon angular operator
\[
  B_H = R(r_+) - i\epsilon A : \Dom(A_0) \to \HH.
\]
Here $\Dom(A_0)$ carries its graph norm $(\|c\|^2+\|A_0c\|^2)^{1/2}$ and $\HH$ its $L^2(d\theta)$ norm; the graph-domain inclusion is compact by Lemma~\ref{domain}. We treat $\gamma_H=-1$ in three steps:
\begin{enumerate}[label=(\arabic*)]
\item \emph{Fredholm index zero and injectivity of $B_H$:} By Lemma~\ref{domain}, $-i\epsilon(A_0 - i) : \Dom(A_0) \to \HH$ is invertible, and the difference $B_H - (-i\epsilon(A_0 - i)) = R(r_+) + \epsilon - i\epsilon\omega V$ is bounded on $\HH$, hence compact from $\Dom(A_0)$ to $\HH$ by the compact resolvent of $A_0$. Thus $B_H$ is Fredholm of index $0$.

Suppose $c \in \Dom(A_0)$ satisfies $B_H c = 0$. Then $Ac$ is a scalar multiple of $c$, so by iteration $c \in \Dom(A^k)$ for all $k\ge 0$. Consider the point-supported distributional pair $(v_{\rm pt}, u_{\rm pt}) = (c\delta_{r_+}, 0)$. It solves \eqref{vu} distributionally on $\R$:
\[
  T_r(c\delta_{r_+}) = \bigl(j(r_+) - \Delta'(r_+)\bigr)c\delta_{r_+} = 0
\]
because $j(r_+) = -\gamma_H\Delta'(r_+) = \Delta'(r_+)$ and $\Delta\delta'_{r_+} = -\Delta'(r_+)\delta_{r_+}$, while the second equation of \eqref{vu} reads $B_H c\,\delta_{r_+} = 0$. Applying Lemma~\ref{van} directly to $(c\delta_{r_+}, 0)$ forces $c = 0$. Therefore $B_H$ is injective, and having Fredholm index $0$, it is also surjective.

\item \emph{Right-hand smoothness of $v$ and $u$:} At $\gamma_H = -1$ (necessarily $\epsilon = +1$), we have $h(r_+) = \Delta'(r_+) - j(r_+) = 0$. Evaluating the second equation of \eqref{ww} at $r = r_+$ gives $B_H w(r_+) = 0$, and injectivity of $B_H$ forces $w(r_+) = 0$. Since $w$ is smooth up to $r_+$ in every $\Dom(A^k)$, $v = \rho^{-1} G_0 w$ and $u = \Delta \rho^{-1} G_0 w_\sharp$ are both smooth from the right up to $r_+$ in every $\Dom(A^k)$.

\item \emph{Distributional extension with a compensating delta term:} By surjectivity of $B_H$, choose $c \in \Dom(A_0)$ solving $B_H c = u(r_+)$, where $u(r_+)$ is the right-hand trace. Since $u(r_+)\in\Dom(A^k)$ for all $k$, the relation $Ac = -i\epsilon(R(r_+)c - u(r_+))$ places $c \in \Dom(A^k)$ for all $k$ by iteration. Setting $\vartheta_+=\mathbf{1}_{[r_+,\infty)}$ and $\delta_+=\delta_{r_+}$, define
\[
  \tilde v = \vartheta_+ v + c\delta_+, \qquad
  \tilde u = \vartheta_+ u,
\]
whose distributional derivatives are $\D_r\tilde v=\vartheta_+ v'+v(r_+)\delta_++c\delta'_+$ and $\D_r\tilde u=\vartheta_+ u'+u(r_+)\delta_+$. Since $\Delta\delta_+=0$ and $\Delta\delta'_+=-\Delta'(r_+)\delta_+$, we have $T_r(c\delta_+)=0$ and $\Delta(v(r_+)\delta_+)=0$ in the first equation of \eqref{vu}, while in the second equation the jump $u(r_+)\delta_+$ matches $(R - i\epsilon A)(c\delta_+) = B_H c\,\delta_+$. Hence $(\tilde v, \tilde u)$ solves \eqref{vu} distributionally on $\R$ with support in $[r_+,\infty)$, and Lemma~\ref{van} gives $\tilde v = \tilde u = 0$.
\end{enumerate}

\begin{proof}[Completion of the proof of Theorem~\ref{main}]
In both cases ($\gamma_H \neq -1$ and $\gamma_H = -1$), we conclude that $v = u = 0$ on $(r_+,\infty)$, and hence $w = w_\sharp = 0$. Because $\Delta > 0$, $Q \neq 0$, and $\det X = Q^2 - M^2 \neq 0$, every algebraic change of variables from $(p,q,k_0,s_0)$ to $(w, w_\sharp)$ is invertible on $(r_+,\infty)\times(0,\pi)$. Thus $p=q=k_0=s_0=0$ on the open exterior away from the axes, and continuity in the regular spin frames extends vanishing to the poles $\theta=0,\pi$.
\end{proof}

\begin{figure}[htbp]
\centering
\includegraphics[width=\textwidth]{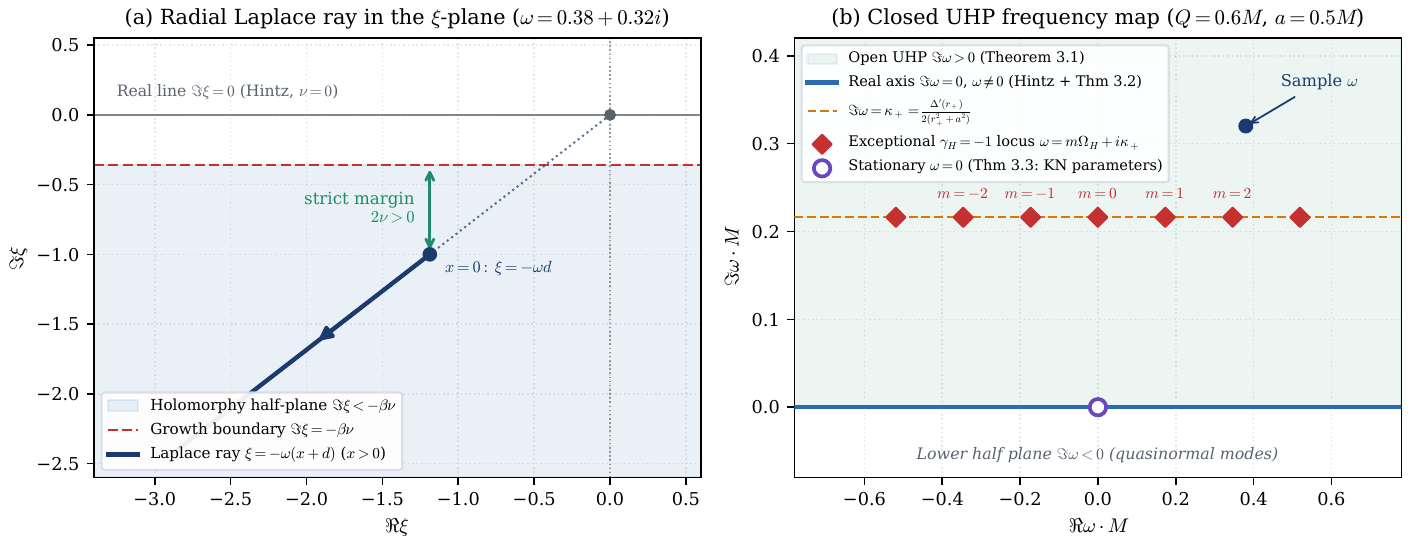}
\caption{Complex-plane geometry for a representative subextremal Kerr--Newman black hole ($Q=0.6M$, $a=0.5M$). (a)~Complex Fourier--Laplace $\xi$-plane for $\omega = (0.38 + 0.32i)M^{-1}$: the ray $\xi = -\omega(x+d)$ ($x>0$) starts at $\xi = -\omega d$ and stays inside the open half-plane of holomorphy $\Im\xi < -\beta\nu$ by vertical margin $2\nu > 0$. (b)~Closed upper half $\omega$-plane partition: Theorem~\ref{main} covers $\Im\omega>0$, Hintz \cite{H} and Theorem~\ref{trec} cover $\Im\omega=0,\;\omega\neq 0$, and Theorem~\ref{tstat} classifies $\omega=0$. The crimson diamonds mark the discrete frequencies $\omega = m\Omega_H + i\kappa_+$ ($m\in\Z$) where the $\epsilon=+1$ horizon indicial exponent hits $\gamma_H=-1$ (Case~2 of Subsection~\ref{subsec:horizon}).}
\label{fig:complex_plane}
\end{figure}

Figure~\ref{fig:complex_plane} illustrates the complex-plane geometry of the radial Laplace transform and the isolated $\gamma_H = -1$ horizon-exponent locus $\omega = m\Omega_H + i\kappa_+$ (where $\Omega_H = a/(r_+^2+a^2)$ is the horizon angular velocity and $\kappa_+ = \Delta'(r_+)/(2(r_+^2+a^2))$ is the surface gravity).

%% file: sec5_recon.tex
\section{Proof of Theorem~\texorpdfstring{\ref{trec}}{3.2}: Nonzero-Frequency Reconstruction}\label{sec:recon}

In this section we pass from geometric linearized Einstein--Maxwell modes (Definition~\ref{gbc}) to the coupled spin systems \eqref{orig} and prove Theorem~\ref{trec}: whenever both spin systems vanish at $\omega\neq 0$, the perturbation is pure gauge.

Subsection~\ref{subsec:bridge} proves Lemma~\ref{bridge}, showing that admissible geometric data produce outgoing radiative amplitudes at $\omega\neq 0$ and Hintz's static conormal bounds \eqref{fourzero} at $\omega=0$, so that for every $\Im\omega\ge 0$ both spin systems (and hence the four linearized Newman--Penrose geodesic and shear coefficients $\kappa^{(1)}, \sigma^{(1)}, \lambda_{\rm NP}^{(1)}, \nu_{\rm NP}^{(1)}$) vanish in the phantom gauge. Subsection~\ref{subsec:ks} then works to first order over the dual numbers ($\eta^2=0$) to construct a global self-dual Killing-spinor two-form $Y \propto (\varphi_{CD}\varphi^{CD})^{-3/4}\varphi_{AB}$ from the aligned Maxwell field; curvature commutation together with electrovac Ricci alignment makes its divergence $\xi^b = \nabla_a Y^{ab}$ a first-order Killing vector with background value $\xi_0 = 3T$ (Lemma~\ref{primary}). In Subsection~\ref{subsec:trec_proof}, linearizing $\Lie_{\xi_\eta}g_\eta = 0$ yields the global metric gauge $X = \dot\xi/(3i\omega)$ at every $\omega\neq 0$, after which Lemma~\ref{duality} rules out any residual field-strength variation and Cartan's formula supplies the electromagnetic scalar gauge.

\subsection{Transfer of geometric boundary conditions}\label{subsec:bridge}
The following lemma connects Definition~\ref{gbc} both to Theorem~\ref{main} (for $\Im\omega>0$) and to Hintz's real-axis theorem \cite{H} (for $\Im\omega=0$).

\begin{lemma}[Transfer of boundary conditions]\label{bridge}
Let $(h,\alpha)$ (or $(h,f)$) be a geometric mode satisfying Definition~\ref{gbc}. Then its phantom-gauge radiative amplitudes satisfy Definition~\ref{bc} when $\omega\neq 0$. When $\omega=0$, they satisfy the same horizon and axis conditions together with the static conormal bounds
\begin{equation}\label{fourzero}
  \psi_2 = O(r^{-3}), \qquad \psi_1 = O(r^{-2}), \qquad
  \psi_{-1} = O(1), \qquad \psi_{-2} = O(r),
\end{equation}
meaning that $(r\D_r)^j\D_\theta^k$ preserves each order for all $j,k\ge 0$. In particular, for any admissible mode with $\Im\omega \ge 0$, both coupled spin systems \eqref{orig} vanish, and the linearized principal null congruences in the phantom gauge are geodesic and shear-free ($\kappa^{(1)}=\sigma^{(1)}=\lambda_{\rm NP}^{(1)}=\nu_{\rm NP}^{(1)}=0$).
\end{lemma}
\begin{proof}
Starting from any regular null tetrad, we may first apply the symmetric metric variation $-\tfrac{1}{2}h^\sharp$ to each frame vector. Because $\Phi_1 = Q/(2\bar\chi^2)$ is nowhere zero on the charged exterior, the two infinitesimal null rotations of \cite{H} that set $\Phi_0^{(1)} = \Phi_2^{(1)} = 0$ are obtained by dividing by $2\Phi_1$. This operation can be performed directly in regular spin charts and in the boosted horizon-penetrating frame. Indeed, in ingoing Kerr coordinates $v = t + r_*$, $\varphi = \phi + \phi_*$, the boosted Kinnersley vectors are
\[
  \Delta\ell = 2(r^2+a^2)\D_v + \Delta\D_r + 2a\D_\varphi, \qquad
  \Delta^{-1} n = -\frac{1}{2\Sigma}\D_r.
\]
Together with $m_{\rm NP}$ (adjusted by $e^{\pm i\varphi}$ in the ingoing polar charts), these form a regular frame across the future horizon. Because the ingoing amplitude is $H^{-1}$ times its BL counterpart, transforming back from the boosted frame produces the weights $H^{-1}\Delta^{b_f} f$ in Definition~\ref{bc}(1), including the four homogeneous NP geodesic and shear coefficients \cite[(2)]{H}; the null-rotation parameters transform locally as spin-frame components in each polar chart.

Near infinity, in retarded coordinates $u_o = t - r_*$, $\varphi_o = \phi - \phi_*$, the Kinnersley tetrad reads
\begin{align*}
  \ell &= \D_r\big|_{u_o,\varphi_o}, \\
  n &= \frac{1}{2\Sigma}\bigl(2(r^2+a^2)\D_{u_o} + 2a\D_{\varphi_o} - \Delta\D_r\bigr), \\
  m_{\rm NP} &= \frac{1}{\sqrt{2}\,\chi}\bigl(ia\sin\theta\,\D_{u_o} + \D_\theta + i\csc\theta\,\D_{\varphi_o}\bigr).
\end{align*}
Passing to the hyperboloidal time $\tau = u_o - L/r$ multiplies amplitudes by $e^{-i\omega L/r}$, so the outgoing amplitude is $e^{-i\omega L/r} H$ times the BL amplitude up to the frame change. Both the Kinnersley frame and its inverse in regular pole charts have finite conformal weights in $1/r$; so do the phantom null rotations (since $1/\Phi_1 = O(r^2)$) and the finite differential expressions for the linearized curvature, Maxwell field, and spin coefficients. Differentiating a mode in outgoing coordinates preserves the conormal polynomial class, establishing Definition~\ref{bc}(2) at $\omega\neq 0$.

For stationary ($\omega=0$) Cartesian symbol data ($h=O_\sym(r^{-1})$, $f=O_\sym(r^{-2})$), differentiating $h$ twice gives linearized Riemann and Weyl tensors of order $O_\sym(r^{-3})$. Because $\Phi_0^{(1)},\Phi_2^{(1)} = O_\sym(r^{-2})$ and $\Phi_1 \sim Q/(2r^2)$, the phantom null rotations are $O_\sym(1)$, and their effect on the linearized Weyl scalars is the rotation parameter times the $O_\sym(r^{-3})$ background Weyl curvature. Consequently, all four raw linearized Weyl scalars $\Psi_0^{(1)},\Psi_1^{(1)},\Psi_3^{(1)},\Psi_4^{(1)}$ are $O(r^{-3})$ in bounded frames, conormally. Multiplying by Hintz's respective rescaling factors $1$, $\sqrt{2}\,\bar\chi$, $\bar\chi^3/\sqrt{2}$, $\bar\chi^4$ gives \eqref{fourzero} together with all conormal derivatives.

Finally, for $\Im\omega>0$ Theorem~\ref{main} applies, and for $\Im\omega=0$ Hintz's real-axis theorem \cite{H} applies (using \eqref{fourzero} at $\omega=0$), showing that both spin systems vanish. Even if only the four Weyl amplitudes $\psi_{\pm 2},\psi_{\pm 1}$ are assumed to vanish, \eqref{orig} gives $F_+ k = F_+ n = F_- s = F_- \ell = 0$; since $F_\pm$ are real-analytic on the connected open orbit rectangle and tend to $3M\neq 0$ as $r\to\infty$, their nonzero set is dense, forcing $k=n=s=\ell=0$ on the closed exterior by continuity in the regular frames.
\end{proof}

\subsection{First-order Killing spinor and aligned Killing current}\label{subsec:ks}
Throughout the geometric reconstruction in this section and Section~\ref{sec:stat}, we work to first order over the ring of dual numbers $\C[\eta]/(\eta^2)$:
\[
  g_\eta = g + \eta h, \qquad F_\eta = F + \eta f, \qquad \eta^2 = 0.
\]
Curvatures, Hodge stars, covariant derivatives, and Lie derivatives refer to $(g_\eta, F_\eta)$ whenever subscripted by $\eta$ or when an identity is asserted ``to first order'' (or ``through first order''). Contracting or differentiating the linearized Einstein--Maxwell equations holds directly in this first-order algebra, and the construction is complex-linear on complexified perturbations, where unprimed and primed spinor variations are independent.

\begin{lemma}[Aligned Killing current]\label{primary}
Suppose a linearized Einstein--Maxwell perturbation has vanishing radiative spin systems in the phantom gauge. Then there exists a globally defined first-order self-dual two-form $Y$ whose divergence $\xi^b = \nabla_a Y^{ab}$ is a Killing vector through first order. Its normalization can be chosen so that its background value is $\xi_0 = 3T$.
\end{lemma}
\begin{proof}
Let $\varphi_{AB}$ denote the unprimed symmetric Maxwell spinor, using the Maxwell and trace-free Ricci spinor conventions of \cite[(1) and preceding display]{CVK} (equivalently \cite{PR}). In a normalized aligned spin dyad, the phantom gauge condition $\Phi_0^{(1)}=\Phi_2^{(1)}=0$ means $\varphi_{00}=\varphi_{11}=0$ and $\varphi_{01}=\varphi \neq 0$ through first order. Set $S_{AB} = \varphi_{AB}/\varphi$ and define
\begin{equation}\label{ks}
  k_{AB} = c_0\,\varphi^{-1/2} S_{AB}.
\end{equation}
Intrinsically, $\varphi$ is the square root of $-\tfrac{1}{2}\varphi_{AB}\varphi^{AB}$ agreeing with the background Kerr--Newman amplitude, whose inverse square root has a global branch proportional on the background to $\bar\chi$. Because the background invariant is nowhere zero on the exterior, the first-order variation of any fractional power is determined by ordinary differentiation. Hence \eqref{ks} (a constant multiple of $(\varphi_{CD}\varphi^{CD})^{-3/4}\varphi_{AB}$) defines a global tensorial self-dual two-form $Y_{AA'BB'} = k_{AB}\varepsilon_{A'B'}$ through first order.

We verify the valence-two Killing-spinor equation $\nabla_{(A|A'|} k_{BC)} = 0$ directly. Fix a primed index $A'$ and write $\nabla_j = \nabla_{jA'}$ for dyad-indexed covariant derivatives. Because $S_{01}=1$ and $S_{00}=S_{11}=0$ in the aligned dyad, trace-freeness of the spin connection gives $(\nabla_j S)_{01} = 0$. The source-free Maxwell equations $\nabla^A{}_{A'}\varphi_{AB} = 0$ read $(\nabla_1\varphi)_{0B} = (\nabla_0\varphi)_{1B}$, which yield
\[
  (\nabla_1 S)_{00} = \nabla_0 \log\varphi, \qquad
  (\nabla_0 S)_{11} = \nabla_1 \log\varphi.
\]
With $k := c_0\varphi^{-1/2}$, the two mixed components of $\nabla_{(A|A'|}k_{BC)} = 0$ vanish:
\[
  2\nabla_0 k + k(\nabla_1 S)_{00} = 0, \qquad
  2\nabla_1 k + k(\nabla_0 S)_{11} = 0.
\]
The two remaining pure components $k(\nabla_0 S)_{00}$ and $k(\nabla_1 S)_{11}$ (for both values of $A'$) measure the covariant rotation of each principal spinor into its complement along its principal null and shear directions; up to nonzero convention factors, they are the four contractions
\[
  g(m_{\rm NP},\nabla_\ell\ell), \quad
  g(m_{\rm NP},\nabla_{m_{\rm NP}}\ell), \quad
  g(\bar m_{\rm NP},\nabla_n n), \quad
  g(\bar m_{\rm NP},\nabla_{\bar m_{\rm NP}} n),
\]
namely $\kappa, \sigma, \nu_{\rm NP}, \lambda_{\rm NP}$, which vanish through first order by Lemma~\ref{bridge} (see \cite[(22)--(23), (29)]{CVK}).

Next we evaluate the symmetrized derivative of $\xi_b=\nabla^cY_{cb}$ (compare \cite[\S2.2]{CVK}). With $[\nabla_a,\nabla_b]v^c=R^c{}_{dab}v^d$ and $\Ric_{ab}=R^c{}_{acb}$, the Killing-spinor equation $\nabla_{(A|A'|}k_{BC)}=0$ expresses the vanishing of the trace-free hook part of $\nabla Y$, leaving only its alternating part and metric trace:
\[
 \nabla_aY_{cb}=\nabla_{[a}Y_{cb]}+
       \tfrac13(g_{ac}\xi_b-g_{ab}\xi_c).
\]
Note also that $\nabla^a\xi_a=0$ by antisymmetry of $Y$ and symmetry of the Ricci tensor. Applying $\nabla^c$ and symmetrizing in $(a,b)$ kills $\nabla^c\nabla_{[a}Y_{cb]}$, while commuting derivatives in $\nabla_a\xi_b=\nabla_a\nabla^c Y_{cb}$ produces $-g^{cd}R^e{}_{cad}Y_{eb}-g^{cd}R^e{}_{bad}Y_{ce}$, whose second term is antisymmetric in $(a,b)$ by pair exchange and antisymmetry of $Y$. Hence
\[
 \tfrac23\nabla_{(a}\xi_{b)}
 =\bigl([\nabla_a,\nabla^c]Y_{cb}\bigr)_{(ab)}
 =\Ric_{(a}{}^cY_{b)c}.
\]
In our $(-+++)$ spin dyad ($\varepsilon_{01}=\varepsilon_{0'1'}=1$, $g_{AA'BB'}=-\varepsilon_{AB}\varepsilon_{A'B'}$, $k_A{}^C=k_{AD}\varepsilon^{DC}$, and $\Ric^{\rm tf}_{AA'BB'}=2\Phi_{AB A'B'}$ with $\Phi_{AB A'B'}=2\varphi_{AB}\widetilde\varphi_{A'B'}$), the scalar trace of $\Ric$ drops out against $Y_{(ab)}=0$, and substituting $Y_{BB'CC'}=k_{BC}\varepsilon_{B'C'}$ yields
\begin{equation}\label{eq:divergence_ricci}
 \nabla_{(a}\xi_{b)}=\tfrac32\Ric_{(a}{}^cY_{b)c}
       =-3 k_{(A}{}^C\Phi_{B)C A'B'} .
\end{equation}
Because $k_{AB}$ is a scalar multiple of $\varphi_{AB}$ through first order, the matrix $\varphi\varepsilon^{-1}\varphi^{\,t}$ is antisymmetric over $\C[\eta]/(\eta^2)$ even when $\varphi_{AB}$ and $\widetilde\varphi_{A'B'}$ vary independently, so the right-hand side of \eqref{eq:divergence_ricci} vanishes and $\xi$ is Killing through first order.

Finally, fix the constant $c_0$ so that on the background Kerr--Newman metric,
\[
  Y_0^{ab} = \bar\chi\,(\ell\wedge n - m_{\rm NP}\wedge\bar m_{\rm NP})^{ab}.
\]
A direct computation in Boyer--Lindquist coordinates (detailed in Appendix~\ref{app:algebra}) yields $\nabla_a Y_0^{ab} = 3T^b$, with zero azimuthal component.
\end{proof}

\subsection{Maxwell completion and proof of Theorem~\texorpdfstring{\ref{trec}}{3.2}}\label{subsec:trec_proof}
Once the metric perturbation is eliminated by a diffeomorphism gauge, the residual electromagnetic perturbation is tightly constrained by the linearized stress-energy tensor and Maxwell equations.

\begin{lemma}[Maxwell completion]\label{duality}
If a linearized electrovac perturbation $(0,f)$ on a charged Kerr--Newman background has zero metric variation, then $f$ is a spacetime-constant infinitesimal duality rotation of $F$ (i.e., $f = \tilde c\,{*F}$ for a constant $\tilde c\in\C$).
\end{lemma}
\begin{proof}
Work in a fixed background frame. Since $h=0$, the linearized Einstein equation requires the variation of the electromagnetic stress-energy tensor to vanish:
\[
  \dot\varphi_{AB}\,\widetilde\varphi_{A'B'} + \varphi_{AB}\,\dot{\widetilde\varphi}_{A'B'} = 0.
\]
Projecting onto the quotient by either nonzero spinor line and comparing the remaining scalar factors gives $\dot\varphi_{AB} = c\,\varphi_{AB}$ and $\dot{\widetilde\varphi}_{A'B'} = -c\,\widetilde\varphi_{A'B'}$ for a scalar function $c$. Substituting $\dot\varphi_{AB} = c\,\varphi_{AB}$ into the source-free Maxwell equation on the fixed metric gives $\varphi_{AB}\nabla^{AA'} c = 0$. Because the background Maxwell field is non-null, $\varphi_{AB}$ is invertible as a $2\times 2$ matrix, forcing $dc = 0$. Thus $c$ is spacetime-constant. Opposite constant rescalings of the self-dual and anti-self-dual parts of $F$ correspond precisely to a constant multiple of ${*F}$ (up to the factor of $i$ determined by the signature convention).
\end{proof}

\begin{proof}[Proof of Theorem~\ref{trec}]
Let $(h,\alpha)$ (or $(h,f)$) be a geometric mode of frequency $\omega\neq 0$ whose spin systems vanish in the phantom gauge. By Lemma~\ref{primary}, there is a globally defined first-order Killing vector $\xi_\eta = 3T + \eta\dot\xi$ solving $\Lie_{\xi_\eta}g_\eta = 0$ to first order. Expanding in $\eta$ gives
\[
  3\Lie_T h + \Lie_{\dot\xi} g = -3i\omega h + \Lie_{\dot\xi} g = 0.
\]
Since $\omega\neq 0$, setting
\begin{equation}\label{gaugex}
  X = \frac{\dot\xi}{3i\omega}
\end{equation}
yields $h = \Lie_X g$. By naturality of the construction of $Y$ and $\xi$ from $(g_\eta, F_\eta)$, the stationarity and axisymmetry of the background, and the fixed global background branch of $\varphi^{-1/2}$, the vector field $X$ is globally defined on the exterior and carries the same mode labels $(\omega,m)$. Because the background Maxwell invariant $\varphi_{CD}\varphi^{CD}$ is nowhere zero at the future event horizon and along the rotation axes, $X$ is smooth across both. Near infinity, inverse powers of the Maxwell invariant carry only finite conformal weights, so $X$ preserves the outgoing conormal polynomial class of Definition~\ref{gbc}.

Notice that fixing the constant $c_0$ on the background selects the pure $(\omega,m)$ representative: rescaling $Y$ by $1+\eta c_1$ for $c_1\in\C$ would shift $\dot\xi$ by $3c_1 T$ and $X$ by $c_1 T/(i\omega)$, a background Killing field preserving $g$ and $F$.

Now subtract the gauge perturbation generated by $X$ from both metric and electromagnetic fields: the residual perturbation has zero metric variation and still carries mode labels $(\omega,m)$. By Lemma~\ref{duality}, the residual field strength is a spacetime-constant multiple of ${*F}$, which is stationary ($\omega=0$). Since $\omega\neq 0$, this constant must vanish, so $f = \Lie_X F$.

In the potential formulation, the residual one-form $\gamma = \alpha - \Lie_X A_{\rm em}$ is therefore closed ($d\gamma = 0$) and has time dependence $e^{-i\omega t}$. Cartan's magic formula gives
\[
  -i\omega\gamma = \Lie_T \gamma = d(\iota_T \gamma) + \iota_T(d\gamma) = d(\iota_T\gamma).
\]
Setting $\lambda = i\omega^{-1}\iota_T\gamma$ yields a global, horizon- and axis-regular scalar of mode $(\omega,m)$ such that $\alpha = \Lie_X A_{\rm em} + d\lambda$.
\end{proof}

%% file: sec6_stationary.tex
\section{Proof of Theorem~\texorpdfstring{\ref{tstat}}{3.3}: Stationary Modes and Counterexamples}\label{sec:stat}

This section classifies stationary ($\omega=0$) modes in the asymptotically flat decay class (Theorem~\ref{tstat}) and deduces Corollary~\ref{combined}.

Subsection~\ref{sec:examples} begins with two explicit stationary dipole solutions on Reissner--Nordstr\"om ($a=0$), showing why the stationary kernel at $a=0$ contains the full three-dimensional spin space $\delta\mathbf{J}\in\C^3$ ($m=0,\pm 1$) and why finite conformal weight alone does not exclude external magnetic fields at $\omega=0$. Subsection~\ref{subsec:normcurrent} uses the asymptotically flat bound $\dot\xi=O(1)$ to normalize the Killing-spinor two-form $Y$ so that $\nabla\cdot Y=3T$ to first order; its real part $\mathcal{P}=\Re Y$ then solves the closed conformal Killing--Yano equation \eqref{principal}, its Hodge dual $J=*\mathcal{P}$ generates a Killing tensor $\mathcal{K}_{ab}=J_{ac}J_b{}^c$ and a second first-order Killing vector $Z=-\mathcal{K}T$ with background value $Z_0=a^2T+a\Phi$ (Lemma~\ref{normcurrent}), and setting $X=-\dot Z/(iam)$ settles all rotating nonaxisymmetric modes ($am\neq 0$). Subsections~\ref{subsec:rotaxis} and~\ref{subsec:rn} then classify the rotating axisymmetric ($a\neq 0,m=0$) and Reissner--Nordstr\"om ($a=0$) sectors to first order via an infinitesimal Carter two-function reduction and a warped-product reduction, respectively. Finally, Subsection~\ref{subsec:global_gauge} extends the reconstructed gauge smoothly across the rotation axes and future horizon by inhomogeneous Killing transport (Lemma~\ref{transport}), bounds its asymptotic growth, and proves linear independence of the Kerr--Newman parameter variations modulo gauge.

\subsection{Two explicit stationary counterexamples}\label{sec:examples}
Before proving Theorem~\ref{tstat}, we exhibit two explicit stationary solutions on electric Reissner--Nordstr\"om ($a=0$) that motivate its hypotheses: one shows why a single axial spin parameter $\delta a$ is insufficient at $a=0$, and the other shows why allowing an arbitrary finite conformal weight at $\omega=0$ admits non-Kerr--Newman solutions.

On electric Reissner--Nordstr\"om with $f_R(r) = 1 - 2M/r + Q^2/r^2$, consider the stationary axial-dipole ansatz to first order:
\begin{align*}
  g_\eta &= -f_R\,dt^2 + \frac{dr^2}{f_R}
            + r^2\bigl\{d\theta^2 + \sin^2\theta\bigl(d\phi - \eta w(r)\,dt\bigr)^2\bigr\}, \\
  A_\eta &= -\frac{Q}{r}\,dt + \eta p(r)\sin^2\theta\,d\phi.
\end{align*}
As verified in Appendix~\ref{app:algebra}, the full linearized Einstein--Maxwell equations reduce to the coupled radial ODE system
\begin{equation}\label{dip}
  (f_R p')' - Q w' - \frac{2p}{r^2} = 0, \qquad
  (r^4 w')' = 4 Q p'.
\end{equation}
This system admits two explicit, linearly independent exact solutions:
\[
  (p_K, w_K) = \left(\frac{Q}{r},\; \frac{2Mr - Q^2}{r^4}\right), \qquad
  (p_B, w_B) = \left(\frac{r^2 - 3Q^2}{2},\; -\frac{2Q}{r}\right).
\]
Both solutions admit global, horizon- and axis-regular ingoing representatives: passing to $dv = dt + dr/f_R$ and $d\varphi = d\phi + \eta w\,dr/f_R$ in the exterior rewrites the perturbed tensors as
\begin{align*}
  g_\eta &= -f_R\,dv^2 + 2\,dv\,dr + r^2\bigl\{d\theta^2 + \sin^2\theta(d\varphi - \eta w\,dv)^2\bigr\}, \\
  A_\eta &= -\frac{Q}{r}\,dv + \eta p\sin^2\theta\,d\varphi,
\end{align*}
which are smooth across the future event horizon $r=r_+$ and at both poles $\theta=0,\pi$.

Because $F\wedge F \equiv 0$ on electric Reissner--Nordstr\"om, its first variation is strictly gauge-invariant and equals
\begin{equation}\label{eq:dFF}
  \delta(F\wedge F) = \frac{4 Q p(r)}{r^2}\cos\theta\,dr\wedge dv\wedge d\Omega.
\end{equation}
\begin{example}[Transverse spin variations at $a=0$]\label{ex:rn_spin}
The pair $(p_K, w_K)$ is the axial Kerr--Newman spin variation $\D_a(g,A_{\rm em})|_{a=0}$, with $\delta(F\wedge F) \propto 4Q^2 r^{-3}\cos\theta$. Rotating its symmetry axis replaces $\cos\theta$ in \eqref{eq:dFF} by the Cartesian sphere coordinates $n_x$ or $n_y$, whose complex linear combinations have azimuthal numbers $m=\pm 1$, lie in the asymptotically flat class $O_\sym(r^{-1})$, and have nonzero gauge-invariant $\delta(F\wedge F)$. Because a rigid rotation of Reissner--Nordstr\"om is an isometry of the background, no diffeomorphism gauge can align a transverse spin perturbation back onto the $z$-axis. Hence at $a=0$ the stationary kernel necessarily contains the full three-dimensional spin vector $\delta\mathbf{J}\in\C^3$.
\end{example}

\begin{example}[Infinitesimal external magnetic field]\label{ex:ext_mag}
The pair $(p_B, w_B)$ represents a Reissner--Nordstr\"om black hole immersed in a weak uniform asymptotic magnetic field. By \eqref{eq:dFF}, its dipole coefficient $4Qp_B(r)/r^2 = 2Q(1 - 3Q^2/r^2)$ approaches the nonzero constant $2Q$ as $r\to\infty$. By contrast, all spin tangents have dipole coefficient $O(r^{-3})$, electric mass and charge tangents have $\delta(F\wedge F)=0$, and magnetic charge is a pure monopole ($\propto d\Omega$ without $\cos\theta$). Thus $(p_B, w_B)$ is not gauge plus any Kerr--Newman parameter tangent, even though it is smooth at the horizon and axes and has finite polynomial conformal weight in an outgoing chart. Indeed, in asymptotically Cartesian coordinates $(x,y,z)$ (where $r^2\sin^2\theta\,d\phi=x\,dy-y\,dx$), one has $h(T,\cdot)=\frac{2Q}{r}(x\,dy-y\,dx)=O(1)$, $\alpha=\frac12(1-3Q^2/r^2)(x\,dy-y\,dx)=O(r)$, and $f=dx\wedge dy+O_\sym(r^{-2})$, violating both the asymptotically flat decay class of Definition~\ref{gbc} and Hintz's static bounds \eqref{fourzero} (the phantom dyad rotation $o\mapsto o-\frac{\Phi_0^{(1)}}{2\Phi_1}\iota$ of size $O(r^2)$ produces $\psi_1=\sqrt{2}\,r\Psi_1^{(1)}\sim O(r^{-1})\not\in O(r^{-2})$).
\end{example}

\begin{figure}[htbp]
\centering
\includegraphics[width=\textwidth]{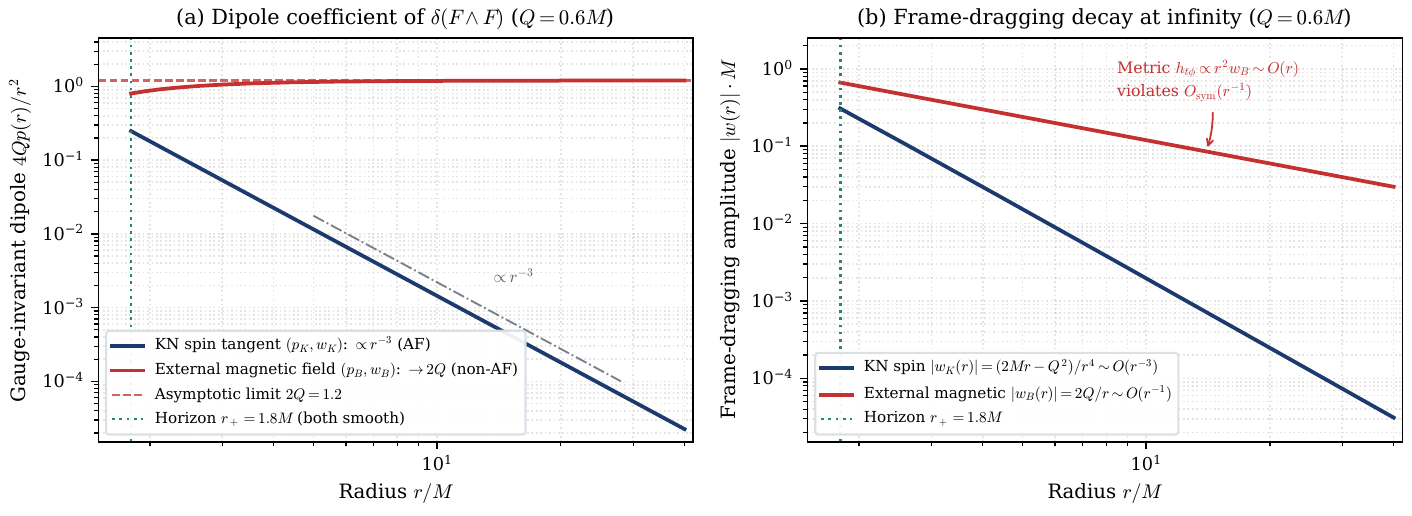}
\caption{Radial profiles on the exterior $r \ge r_+ = 1.8M$ of an electric Reissner--Nordstr\"om black hole ($Q=0.6M$) for the two exact dipole solutions of \eqref{dip}. (a)~Gauge-invariant dipole coefficient $4Qp(r)/r^2$ of $\delta(F\wedge F)$ in \eqref{eq:dFF}: the Kerr--Newman spin tangent $(p_K,w_K)$ decays as $O(r^{-3})$, whereas the horizon-smooth external magnetic field $(p_B,w_B)$ approaches $2Q=1.2$. (b)~Frame-dragging amplitude $|w(r)|$: $|w_K(r)|=O(r^{-3})$ lies in $O_\sym(r^{-1})$, whereas $|w_B(r)|=2Q/r$ induces $h_{t\phi} \propto r^2 w_B = O(r)$ and violates Definition~\ref{gbc} at $\omega=0$.}
\label{fig:rn_counterexamples}
\end{figure}

Figure~\ref{fig:rn_counterexamples} contrasts the radial behavior of the gauge-invariant dipole coefficient \eqref{eq:dFF} and frame-dragging amplitude $|w(r)|$ for both solutions on $r \ge r_+$.

\subsection{Normalized principal two-form and the secondary Killing vector}\label{subsec:normcurrent}
We now begin the proof of Theorem~\ref{tstat}. First, reduce to real perturbations: for a complex stationary mode of azimuth $m$, its complex conjugate is an admissible geometric stationary mode of azimuth $-m$, so Lemma~\ref{bridge} applies to both separately and both the real and imaginary parts have vanishing radiative spin systems. All tensors below are defined through first order ($\eta^2=0$); the complex mode statements follow at the end by complexification and projection onto the azimuthal Fourier mode $m$.

\begin{lemma}[Normalized principal form and secondary Killing vector]\label{normcurrent}
For a real stationary asymptotically flat mode with vanishing radiative spin systems, the self-dual two-form $Y$ of Lemma~\ref{primary} can be rescaled by a spacetime constant $1+O(\eta)$ so that $\nabla\cdot Y = 3T$ through first order. Its real part $\mathcal{P} = \Re Y$ then satisfies the closed conformal Killing--Yano equation
\begin{equation}\label{principal}
  \nabla_c \mathcal{P}_{ab} = g_{ca} T_b - g_{cb} T_a, \qquad \Lie_T \mathcal{P} = 0.
\end{equation}
Moreover, setting $J = *\mathcal{P}$ and $\mathcal{K}_{ab} = J_{ac} J_b{}^c$, the vector field $Z^a = -\mathcal{K}^a{}_b T^b$ is Killing through first order and has background value $Z_0 = a^2 T + a\Phi$.
\end{lemma}
\begin{proof}
\emph{Step 1 (Normalization of $Y$).}
Since $\omega = 0$, expanding $\Lie_{\xi_\eta} g_\eta = 0$ gives $\Lie_{\dot\xi} g = 0$, so $\dot\xi$ is a stationary Killing vector of the background Kerr--Newman metric. From \eqref{ks} and the asymptotically flat symbol bounds $h = O_\sym(r^{-1})$, $f = O_\sym(r^{-2})$, we have $Y_0 = O_\sym(r)$ and $\dot Y = O_\sym(r)$ in asymptotically Cartesian coordinates, whence $\dot\xi = O(1)$.

We claim that any bounded stationary Killing vector field of the background Kerr--Newman exterior is a constant multiple of $T$.
\begin{itemize}[leftmargin=1.8em]
\item For $a\neq 0$, consider the scalar curvature invariants $\Ric_{ab}\Ric^{ab} \propto Q^4/\Sigma^4$ and the complex quadratic Weyl invariant proportional to $\Psi_2^2$, where $\Psi_2 = (Q^2 - M\chi)/(\chi\bar\chi^3)$ \cite{H}. Near infinity away from the poles, $\Sigma$ and $\Im\Psi_2 = -3Ma\cos\theta/r^4 + O(r^{-5})$ (taking the smooth nonzero branch of $\Psi_2$ there) have linearly independent gradients. Any Killing field must preserve both, so it has only $t$ and $\phi$ components. The $rB$ and $\theta B$ Killing equations ($B\in\{t,\phi\}$) make these components independent of $(r,\theta)$ because the orbit metric block is invertible; stationarity and the $\phi B$ equations make them constant. Thus the Killing field is a constant combination $c_1 T + c_2 \Phi$, and Killing transport propagates this equality globally. Since $\Phi$ grows like $O(r)$ in Cartesian components, boundedness forces $c_2 = 0$.
\item For $a=0$ (Reissner--Nordstr\"om), $\Ric_{ab}\Ric^{ab} \propto Q^4/r^8$ fixes $r$, and the $rt, rA, tA$ Killing equations force a constant multiple of $T$ plus an $r$-independent sphere Killing field; boundedness again kills the sphere rotation.
\end{itemize}
Applying this to both the real and imaginary parts of $\dot\xi$ gives $\dot\xi = cT$ for a constant $c\in\C$. Replacing $Y$ by $(1 - \eta c/3)Y$ fixes $\nabla_a Y^{ab} = 3T$ through first order.

\emph{Step 2 (Closed CKY and Killing-tensor equations).}
Because $k_{AB}$ solves the valence-two Killing-spinor equation, its corresponding self-dual two-form $Y$ is conformal Killing--Yano (its trace-free hook derivative is $\nabla_{(A|A'|} k_{BC)} = 0$; see \cite[\S 2.3]{CVK}, \cite{PR}, \cite[\S 2.8]{FKK}). Up to convention sign, $\Im Y = *\mathcal{P}$; since $\nabla\cdot Y = 3T$ is real, $\nabla\cdot(*\mathcal{P}) = 0$, which is equivalent to $d\mathcal{P} = 0$. The trace part of the conformal Killing--Yano equation in dimension $4$ then gives \eqref{principal} (with factor $1/(4-1) = 1/3$ multiplying $\nabla\cdot \mathcal{P} = 3T$). Stationarity gives $\Lie_T \mathcal{P} = 0$.

Since $d\mathcal{P} = 0$, the Hodge dual $J = *\mathcal{P}$ satisfies $\nabla_c J_{ab} = \nabla_{[c} J_{ab]}$, i.e., $J$ is a Killing--Yano two-form. By the Leibniz rule, $\mathcal{K}_{ab} = J_{ac} J_b{}^c$ is a symmetric Killing tensor: $\nabla_{(a} \mathcal{K}_{bc)} = 0$ \cite[\S 2.5]{FKK}. Furthermore, contracting \eqref{principal} with $T^c$ gives $\nabla_T \mathcal{P} = 0$ (since $T_a T_b - T_b T_a = 0$), hence $\nabla_T \mathcal{K} = 0$. Combining $\Lie_T \mathcal{K} = 0$ with $\nabla_T \mathcal{K} = 0$ yields $\mathcal{K}_{c(a}\nabla_{b)} T^c = 0$. Therefore
\[
  \nabla_{(a}(\mathcal{K}_{b)c} T^c) = (\nabla_{(a} \mathcal{K}_{b)c}) T^c + \mathcal{K}_{c(a}\nabla_{b)} T^c
  = -\tfrac{1}{2}\nabla_T \mathcal{K}_{ab} + \mathcal{K}_{c(a}\nabla_{b)} T^c = 0,
\]
showing that $Z^a = -\mathcal{K}^a{}_b T^b$ is Killing through first order.

\emph{Step 3 (Background value of $Z$).}
Finally, write $y = a\cos\theta$. On the background in signature $(-+++)$, the coefficients of $\mathcal{P}$ on the oriented unit area forms of the principal radial Lorentz plane and angular spacelike plane have magnitudes $r$ and $|y|$; Hodge duality swaps these two planes, so the endomorphism $\mathcal{K}^a{}_b$ has eigenvalues $-y^2$ on the radial plane and $r^2$ on the angular plane. From the Kinnersley tetrad, the projections of $T$ onto these two planes are $\bigl((r^2+a^2)T + a\Phi\bigr)/\Sigma$ and $\bigl(-a^2\sin^2\theta\,T - a\Phi\bigr)/\Sigma$, respectively. Evaluating $-\mathcal{K}T$ gives
\[
  Z_0 = \frac{y^2\bigl((r^2+a^2)T + a\Phi\bigr) + r^2\bigl(a^2\sin^2\theta\,T + a\Phi\bigr)}{r^2 + y^2} = a^2 T + a\Phi. \qedhere
\]
\end{proof}

\paragraph{Resolution of rotating nonaxisymmetric modes ($am \neq 0$).}
Before tackling the axisymmetric and Reissner--Nordstr\"om sectors, observe that Lemma~\ref{normcurrent} directly classifies all stationary modes with $a\neq 0$ and $m\neq 0$. Expanding $\Lie_{Z_\eta} g_\eta = 0$ to first order on a stationary mode of azimuth $m$ gives
\[
  \Lie_{Z_0} h + \Lie_{\dot Z} g = iam\, h + \Lie_{\dot Z} g = 0.
\]
Setting $X = -\dot Z/(iam)$ (or taking the $m$-th azimuthal Fourier projection of this construction on real stationary data) produces a global, horizon- and axis-regular vector field satisfying $h = \Lie_X g$. After subtracting the gauge generated by $X$, Lemma~\ref{duality} leaves only a spacetime-constant duality rotation, which is axisymmetric ($m=0$) and therefore vanishes when $m\neq 0$. For a closed residual potential $\gamma = \alpha - \Lie_X A_{\rm em}$, Cartan's formula $im\gamma = \Lie_\Phi\gamma = d(\iota_\Phi\gamma)$ yields a global scalar gauge. This proves Theorem~\ref{tstat} whenever $am\neq 0$.

\subsection{The rotating axisymmetric sector (\texorpdfstring{$a\neq 0$, $m=0$}{a != 0, m = 0})}\label{subsec:rotaxis}
Assume now that $a\neq 0$ and $m=0$, working with a real perturbation. We derive an infinitesimal version of the Carter two-function canonical metric directly to first order. Throughout this subsection, metric and tensor symbols denote the formal perturbed (dual-number) tensors.

\paragraph{Step 1: Spectral eigenplanes and coordinates $(R, Y_c)$.}
On the background exterior, the endomorphism $(\mathcal{P}^\sharp)^2$ has distinct eigenvalues $r^2$ on the radial Lorentz two-plane and $-y^2 = -a^2\cos^2\theta$ on the angular spacelike two-plane, with spectral gap $r^2 + y^2 > 0$ everywhere. Hence the orthogonal spectral projectors onto the perturbed radial plane $E_r$ and angular plane $E_y$ persist smoothly to first order (for instance via a local spectral contour and first-order resolvent expansion), preserving their ranks and metric signatures. On any oriented two-plane, a skew-symmetric endomorphism is a scalar multiple of the oriented area endomorphism. Let $R$ and $Y_c$ (with bodies $r$ and $y=a\cos\theta$) denote these signed coefficients on $E_r$ and $E_y$, extending the background orientations. Importantly, $Y_c$ is smooth even across the equator $y=0$, because it is defined by the oriented area contraction rather than a square root. On the open orbit rectangle $\mathcal{R} = \{r>r_+,\; 0<\theta<\pi\}$, $(R, Y_c)$ are independent base coordinates since their body Jacobian is $-a\sin\theta \neq 0$.

Evaluating \eqref{principal} on an oriented unit frame in each eigenplane differentiates its coefficient (since the covariant derivative of a unit area bivector has no component within the same plane). Letting $T = T_r + T_y$ be the decomposition of $T$ into $E_r \oplus E_y$, this yields
\begin{equation}\label{planes}
\begin{gathered}
  dR \in E_r^*, \qquad dY_c \in E_y^*, \qquad
  p := |dR|^2 = -g(T_r, T_r), \qquad q := |dY_c|^2 = g(T_y, T_y), \\
  T = T_r + T_y, \qquad Z = Y_c^2 T_r - R^2 T_y.
\end{gathered}
\end{equation}
In fact, $dR$ and $dY_c$ are the oriented area duals of $T_r$ and $T_y$ in their respective planes. On the body, $p_0 = \Delta/\Sigma > 0$ and $q_0 = (a^2 - y^2)/\Sigma > 0$ on $\mathcal{R}$.

Because $\Lie_T h = \Lie_\Phi h = 0$, $\dot Z$ is a stationary axisymmetric background Killing field. By the rotating Killing-algebra calculation in Lemma~\ref{normcurrent} (prior to imposing boundedness), $\dot Z$ is a constant linear combination of $T$ and $\Phi$, so there exist spacetime-constant dual numbers $A_c, B_c$ such that
\begin{equation}\label{orbcoeff}
  \Phi = A_c T + B_c Z, \qquad (A_c)_0 = -a, \quad (B_c)_0 = \frac{1}{a}.
\end{equation}

\paragraph{Step 2: Circularity and the Carter two-function form.}
We establish electrovac circularity over $\C[\eta]/(\eta^2)$ (compare \cite[\S8.1]{CCH}). Using the perturbed Hodge star $*_\eta$, both $G=F+\eta f$ and $G=*_\eta(F+\eta f)$ are closed two-forms invariant under the commuting Killing fields $T$ and $\Phi$ ($m=\omega=0$), so Cartan's formula gives
\[
 d(\iota_\Phi\iota_TG)=\Lie_\Phi\iota_TG-\iota_\Phi(\Lie_TG-\iota_TdG)=0,
\]
and vanishing of $\Phi$ on the rotation axes sets both constants $\iota_\Phi\iota_T G$ to zero through first order. On the open rectangle $\mathcal{R}$, the orbit Gram matrix $G_{AB}=g(\D_{y^A},\D_{y^B})$ ($y^A=t,\phi$) has body determinant $-\Delta\sin^2\theta<0$, splitting the tangent bundle orthogonally into the orbit plane $E$ and $E^\perp$, whose area forms are interchanged by $*_\eta$. The vanishing of $\iota_\Phi\iota_T G$ means that the formal Maxwell two-form vanishes on both $E\wedge E$ and $E^\perp\wedge E^\perp$; its skew endomorphism therefore swaps $E$ and $E^\perp$, so its square and hence the electrovac Ricci endomorphism preserve $E$ through first order.

Now for either Killing generator $V\in\{T,\Phi\}$, put $v=V^\flat$ and $\omega_V=*(v\wedge dv)=\iota_V *dv$. By the Killing equation and curvature commutation ($\nabla^a(dv)_{ab}=-2\Ric_{bc}V^c$, i.e.\ $d*dv=2*\Ric(V)^\flat$ in signature $(-+++)$ with $\alpha\wedge *\beta=\langle\alpha,\beta\rangle\,{\rm vol}$), we have $d\omega_V=-2\iota_V*\Ric(V)^\flat$. For the other generator $W$, $\Lie_W\omega_V=0$ and invariance of $E$ under $\Ric$ yield $d(\iota_W\omega_V)=2\iota_W\iota_V*\Ric(V)^\flat=0$; vanishing of $\Phi$ on the axis forces $\iota_W\omega_V=0$, i.e.\ $T^\flat\wedge\Phi^\flat\wedge dV^\flat=0$ for both $V\in\{T,\Phi\}$. Thus $dV^\flat$ annihilates $E^\perp\wedge E^\perp$, proving Frobenius integrability of $E^\perp$ through first order: in coordinates $x^i=(r,\theta)$, the horizontal connection coefficients $C_i^A=(G^{-1})^{AB}g_{Bi}$ satisfy $\D_i C_j^A-\D_j C_i^A=0$, so on the simply connected rectangle $\mathcal{R}$ each one-form $C^A$ is exact and a single-valued base shift of $(t,\phi)$ eliminates the mixed metric terms.

Let $d\tau, d\sigma$ be the resulting closed orbit coframes dual to $T, Z$ (after the constant linear change of basis \eqref{orbcoeff}; the angle $\sigma$ may be periodic). From \eqref{planes}, evaluating on $T$ and $Z$ reproduces the full orbit metric block while the base inverse metric is diagonal, giving
\begin{equation}\label{canonical}
  g = \frac{dR^2}{p} + \frac{dY_c^2}{q}
      - p(d\tau + Y_c^2 d\sigma)^2 + q(d\tau - R^2 d\sigma)^2.
\end{equation}
Put $S = R^2 + Y_c^2$. Because $\mathcal{K}_{ab}$ is a Killing tensor, its quadratic function $G = \mathcal{K}^{ab} P_a P_b$ Poisson-commutes with the geodesic Hamiltonian $H = \tfrac{1}{2} g^{ab} P_a P_b$ as a polynomial in all momenta. Restricting to zero cyclic momenta ($P_\tau = P_\sigma = 0$), we have $H = \tfrac{1}{2}(p P_R^2 + q P_Y^2)$ and $G = -Y_c^2 p P_R^2 + R^2 q P_Y^2$. The two mixed cubic coefficients of $\{H, G\} = 0$ are
\[
  q\,\D_{Y_c}(S p) = 0, \qquad -p\,\D_R(S q) = 0.
\]
Since $p, q$ have strictly positive bodies on $\mathcal{R}$, it follows that
\[
  p = \frac{D_R(R)}{S}, \qquad q = \frac{D_Y(Y_c)}{S},
\]
constructing to first order the two-function canonical Carter metric of \cite[(3.9)]{FKK}.

\paragraph{Step 3: Trace equation, polar roots, and elementary flatness.}
For any two functions $D_R(R), D_Y(Y_c)$, the off-shell scalar curvature of \eqref{canonical} satisfies
\[
  \Scal = -\frac{D_R''(R) + D_Y''(Y_c)}{S},
\]
by \cite[(3.9), (3.13)--(3.14)]{FKK} (an algebraic differential identity valid over $\C[\eta]/(\eta^2)$). Since the Maxwell stress-energy tensor is trace-free, $\Scal = 0$, so $D_R''(R) = -D_Y''(Y_c)$ is constant on $\mathcal{R}$. Thus there exist dual-number constants $c, \mu, n_0, k_R, k_Y$ with
\[
  D_R(R) = c R^2 - 2\mu R + k_R, \qquad D_Y(Y_c) = -c Y_c^2 + 2 n_0 Y_c + k_Y.
\]
From \eqref{canonical}, $g(T,T) = -c + (2\mu R + 2n_0 Y_c + k_Y - k_R)/S$. The asymptotically flat estimate $\dot R, \dot Y_c = O(r)$ from Lemma~\ref{normcurrent} makes the fraction $O(r^{-1})$ through first order, forcing $c = 1$.

At the north and south poles, $d(Y_c)_0 = 0$, so $|dY_c|^2 = q = 0$ through first order, making the polar values $Y_N, Y_S$ of $Y_c$ constant simple roots of $D_Y$ extending $+a$ and $-a$. Moreover, $g(T,\Phi) = 0$ at both poles; by \eqref{orbcoeff} and \eqref{canonical},
\[
  g(T,\Phi)\big|_{D_Y=0} = -\frac{D_R(R)}{S}(A_c + B_c Y_c^2) = 0.
\]
Because $D_R$ has nonvanishing body at every exterior radius, $A_c + B_c Y_N^2 = A_c + B_c Y_S^2 = 0$. Writing $Y_s=s a+\eta u_s$ ($s=+1$ north, $s=-1$ south), $n_0=\eta n_1$, $k_Y=a^2+\eta k_1$, $A_c=-a+\eta A_1$, and $B_c=a^{-1}+\eta B_1$, the root and mixed-orbit conditions at the two poles read
\[
 u_s=n_1+\frac{s k_1}{2a},\qquad A_1+a^2 B_1+2s u_s=0.
\]
Subtracting the second equation across $s=\pm 1$ yields $u_++u_-=0$, hence $n_1=0$ and $Y_N=-Y_S=:a_*$ ($\dot a_*=k_1/(2a)$), so
\[
  n_0 = 0, \qquad k_Y = a_*^2, \qquad A_c = -B_c a_*^2.
\]

Next, set $L = g(\Phi,\Phi)$. Substituting $A_c = -B_c a_*^2$ into \eqref{canonical} gives
\[
  L = \frac{B_c^2}{S}\bigl\{D_Y(R^2+a_*^2)^2 - D_R(Y_c^2 - a_*^2)^2\bigr\}
    = B_c^2(R^2+a_*^2)D_Y + O(D_Y^2)
\]
near either perturbed root $Y_s=s a_*$. With $K_*=R^2+a_*^2$ at fixed $R$, we have $L_R=O(D_Y)$ and $L_{Y_c}=B_c^2 K_* D_Y'(Y_s)+O(D_Y)$, so $|dL|^2=pL_R^2+qL_{Y_c}^2=B_c^4 K_*D_Y'(Y_s)^2D_Y+O(D_Y^2)$ while $4L=4B_c^2 K_*D_Y+O(D_Y^2)$. In regular transverse Cartesian coordinates at distance $z$ from the axis, $Y_c-Y_s$ equals $z^2$ times a smooth factor with nonzero body, while the $2\pi$-periodic generator $\Phi=x\D_y-y\D_x$ in the normal metric $\lambda_\eta(dx^2+dy^2)$ gives $L=\lambda_\eta z^2+O(z^4)$ and $|dL|^2=4\lambda_\eta z^2+O(z^4)$. Canceling $z^2$ and letting $z\to 0$ therefore yields
\[
 1 = \lim_{z\to 0}\frac{|dL|^2}{4L}
 =\frac{B_c^2}{4}(-2s a_*)^2
 =1+2\eta\left(a B_1+\frac{\dot a_*}{a}\right),
\]
giving $B_1=-\dot a_*/a^2$, i.e.\ $B_c=1/a_*$ and $A_c=-a_*$. On any axial circle, \eqref{orbcoeff} then gives $\oint d\tau = 2\pi A_c$ and $\oint d\sigma = 2\pi B_c$, so $\oint(d\tau+a_*^2 d\sigma)=0$ and $\oint a_* d\sigma=2\pi$ through first order.

Defining $\Theta, t', \phi'$ by $Y_c = a_*\cos\Theta$, $d\tau = dt' - a_* d\phi'$, and $d\sigma = d\phi'/a_*$, we have $T = \D_{t'}$, $\Phi = \D_{\phi'}$, $\phi'$ retains period $2\pi$, and $(t'-t,\phi'-\phi)$ are single-valued base functions on $\mathcal{R}$. In these coordinates, \eqref{canonical} is the Boyer--Lindquist Kerr--Newman metric with mass $\mu$, spin $a_*$, and electric charge $q_* = \operatorname{sign}(Q)\sqrt{k_R - a_*^2}$ (whose body radicand is $Q^2 > 0$). Subtracting the electric Kerr--Newman parameter variation $(\delta M, \delta Q, \delta a)$ and the metric gauge constructed above leaves zero metric variation, so Lemma~\ref{duality} leaves at most the stationary magnetic duality rotation. (Global regularity of the gauge across the axis and horizon is established in Subsection~\ref{subsec:global_gauge}.)

\subsection{The degenerate principal form at Reissner--Nordstr\"om (\texorpdfstring{$a=0$}{a = 0})}\label{subsec:rn}
When $a=0$, the angular eigenvalue $y = a\cos\theta$ vanishes on the background, so one cannot divide by $Y_c$ or $a$. Nevertheless, the squared eigenvalues of $(\mathcal{P}^\sharp)^2$ on the background are $r^2$ and $0$, which remain distinct everywhere in the exterior. Thus the orthogonal eigenplane projectors $E_r, E_y$ and the smooth signed area coefficients $R = r + \eta u$ and $Y_c = \eta v$ persist, and all algebraic and differential identities in \eqref{planes} remain valid.

\paragraph{Step 1: Removing the spin triplet $\delta\mathbf{J}$.}
Since $Z_0 = 0$, $\dot Z$ is a background Killing vector. Differentiating the projection identity $Z = Y_c^2 T_r - R^2 T_y$ and using $(T_y)_0 = 0$ gives $\dot Z = -r^2 \dot T_y$, which is tangent to the background $2$-spheres. The $tA$ and $rA$ Killing equations force $\dot Z$ to be a $(t,r)$-independent sphere Killing field, i.e., an element of $\mathfrak{so}(3)$. Every element of $\mathfrak{so}(3)$ is realized by an exact spin-vector variation of Reissner--Nordstr\"om: along axial Kerr--Newman, $Z = a^2 T + a\Phi$, whose derivative at $a=0$ is $\Phi$, and fixed background rotations realize the other two axes. Because the normalized construction of Lemma~\ref{normcurrent} is linear at first order, subtracting the corresponding physical spin-vector variation ($\delta\mathbf{J} = M\delta\mathbf{a}$) reduces to a residual perturbation with $Z = 0$ through first order. Hence $T_y = 0$, and the area-dual gradient formula in \eqref{planes} gives $dY_c = 0$, so $Y_c$ is a spacetime constant of order $\eta$.

\paragraph{Step 2: Eliminating the first-order NUT constant by Stokes' theorem.}
Set $f_0 = -g(T,T) = |dR|^2$ (positive body $1 - 2M/r + Q^2/r^2$ on the exterior) and $\vartheta = -T^\flat/f_0$, so $\vartheta(T) = 1$. The radial plane $E_r$ is spanned by $T$ and $U = \nabla R$. In our orientations, $\mathcal{P} = -R\,dR\wedge\vartheta \pm Y_c\varepsilon_y$, where $\varepsilon_y$ is the angular area two-form with body $r^2 d\Omega$ (the sign of the second term is immaterial). Since $Y_c$ is constant of order $\eta$, the closure condition $d\mathcal{P} = 0$ becomes
\[
  dR\wedge(R\,d\vartheta \pm 2R Y_c\,d\Omega) = 0.
\]
Pulling the bracketed two-form back to a global $2$-sphere $t=0$, $R = r_0$ (the first-order graph $r = r_0 - \eta u(r_0,\theta,\phi)$) and integrating gives $0$ for $\int d\vartheta$ by Stokes' theorem, whereas $\int d\Omega = 4\pi$. Therefore $Y_c = 0$. (Allowing an axial string singularity or a nontrivial time bundle would obstruct Stokes' theorem and admit a NUT mode.)

\paragraph{Step 3: Warped-product reduction and round-sphere rigidity.}
We now have $dR\wedge d\vartheta = 0$. From \eqref{principal}, $\nabla_T \mathcal{P} = 0$, so $\nabla_T$ preserves the distinct eigenplanes $E_r, E_y$. In particular $\nabla_T T = \tfrac{1}{2}\nabla f_0$ lies in $E_r$; together with $T(f_0) = 0$, this forces $f_0 = f_0(R)$. Moreover, $\Lie_T \mathcal{P} = \nabla_T \mathcal{P} = 0$ implies $[\nabla T, \mathcal{P}^\sharp] = 0$, so $dT^\flat$ has no mixed radial--angular components. By Cartan's formula and $\vartheta(T) = 1$, $\iota_T d\vartheta = 0$, so the only possible components of $d\vartheta$ would be of the form $dR\wedge(\text{angular }1\text{-form})$; however $dT^\flat = -df_0\wedge\vartheta - f_0 d\vartheta$ has no such component. Thus $d\vartheta = 0$.

Because the open exterior is simply connected, we may write $\vartheta = dt'$ globally. The vector field $U/f_0$ commutes with $T$, annihilates $t'$, and satisfies $(U/f_0)(R) = 1$. Transporting angular coordinates $(x^A)$ from a fixed reference sphere along the flow of $U/f_0$ globally identifies the sphere fibers on every finite radial interval and puts the metric in block-diagonal form with components $-f_0$, $f_0^{-1}$, and $g_{AB}(R,x)$. The $(A,t',B)$ component of \eqref{principal} reads
\[
  -\Gamma^R_{AB} \mathcal{P}_{t'R} = \tfrac{1}{2} R f_0\,\D_R g_{AB} = f_0 g_{AB},
\]
which integrates to $g_{AB}(R,x) = R^2 \gamma_{AB}(x)$, yielding the warped product
\[
  g = -f_0(R)\,dt'^2 + \frac{dR^2}{f_0(R)} + R^2 \gamma_{AB}(x)\,dx^A dx^B,
\]
where $\gamma$ is a smooth formal metric on $S^2$ with unit-round body $\gamma_{\rm round}$.

By the warped-product scalar curvature formula \cite[Ch.~7]{ONeill} (using base scalar curvature $-f_0''$, $\square_{\rm base} R = f_0'$, and $|dR|^2 = f_0$), the trace-free Einstein--Maxwell equation $\Scal = 0$ becomes
\[
  0 = -f_0'' - \frac{4f_0'}{R} + \frac{2K_\gamma - 2f_0}{R^2},
\]
where $K_\gamma$ is the Gaussian curvature of $\gamma$. Equivalently, $(R^2 f_0)'' = 2 K_\gamma$, so $K_\gamma = k$ is constant and $f_0(R) = k - 2\mu/R + b_0/R^2$. Asymptotic flatness fixes $k = 1$.

It remains to note that every infinitesimal deformation of the unit round sphere $(S^2, \gamma_{\rm round})$ preserving $K_\gamma = 1$ is a sphere diffeomorphism gauge. Indeed, the trace-free symmetrized gradient on $S^2$ is elliptic, and its formal adjoint kernel consists of trace-free divergence-free symmetric $2$-tensors, whose $zz$-components in stereographic coordinates are holomorphic quadratic differentials; these vanish on $\C\mathbb{P}^1$ by regularity at $1/z = 0$ and Liouville's theorem. By the elliptic Fredholm alternative, a sphere Lie derivative removes the trace-free part of $\dot\gamma$. The remaining conformal variation $2v\gamma_{\rm round}$ has Gaussian curvature variation $-(\Delta_{\rm round} + 2)v = 0$; such $\ell=1$ spherical harmonics obey $\nabla^2 v = -v\gamma_{\rm round}$, so $2v\gamma_{\rm round} = \Lie_{-\nabla v}\gamma_{\rm round}$.

Thus the metric is Reissner--Nordstr\"om with mass $\mu$ and electric charge $\operatorname{sign}(Q)\sqrt{b_0}$ through first order. Completing the Maxwell field by Lemma~\ref{duality} and reinserting the three spin variations $\delta\mathbf{J}$ completes the local classification at $a=0$ (matching the six-dimensional parameter space of \cite[\S 6.2]{G1} in the field-strength formulation).

\subsection{Global gauge regularity, parameter independence, and Corollary~\texorpdfstring{\ref{combined}}{3.4}}\label{subsec:global_gauge}
In both the rotating case (Subsection~\ref{subsec:rotaxis}) and the Reissner--Nordstr\"om case (Subsection~\ref{subsec:rn}), the single-valued base shifts and matched periods produce a single-valued infinitesimal gauge vector field $X$ on the open exterior away from the rotation axes, satisfying $2\nabla_{(a}X_{b)} = H_{ab}$, where $H = h - h_{\rm KN\text{-}param}$ is the difference between the perturbation and the identified Kerr--Newman parameter tangent (taken in a smooth ingoing identification at the horizon, matched across a compact region to a stationary asymptotically Cartesian identification near infinity).

\begin{lemma}[Inhomogeneous Killing-transport extension]\label{transport}
Suppose a single-valued exterior vector field $X$ solves $2\nabla_{(a}X_{b)} = H_{ab}$ away from a regular rotation axis, where $H$ and the background metric are smooth across the axis and through a horizon-penetrating chart. Then $X$ extends smoothly across the axis and up to the future event horizon.
\end{lemma}
\begin{proof}
\emph{Step 1 (Transport system).}
Set $S_{ab}=\nabla_{[a}X_{b]}$. Differentiating $2\nabla_{(a}X_{b)}=H_{ab}$, commuting covariant derivatives via $[\nabla_c,\nabla_a]X_b=-R^d{}_{bca}X_d$, and applying the first Bianchi identity and cyclic permutation shows that $(X,S)$ obeys the closed first-order linear transport system
\[
 \nabla_a X_b=S_{ab}+\tfrac12H_{ab},\qquad
 \nabla_c S_{ab}=R^d{}_{cab}X_d+
                \tfrac12(\nabla_a H_{cb}-\nabla_b H_{ca}).
\]

\emph{Step 2 (Extension across the axis and horizon).}
Near either axis--horizon intersection, pass to the regular ingoing coordinates $v=t+r_*$, $\rho=r-r_+$, $x=\sin\theta\cos\varphi$, $y=\sin\theta\sin\varphi$ ($\varphi=\phi+\phi_*$). Writing $b_{\rm ax}=x\,dy-y\,dx=\sin^2\theta\,d\varphi$, the background metric reads
\[
 -dv^2+2(dv-a b_{\rm ax})\,dr+\Sigma\,d\Omega^2+a^2 b_{\rm ax}^2
 +\frac{2Mr-Q^2}{\Sigma}(dv-a b_{\rm ax})^2,
\]
which is smooth across both the horizon $\rho=0$ and the codimension-two axis $x=y=0$, as is $H$ by hypothesis. Fix a convex chart neighborhood of the corner and a basepoint in the exterior with $(x,y)=(b,0)$, $b>0$. Integrating the linear transport ODE from this basepoint along straight coordinate segments defines a smooth pair $(\widetilde X,\widetilde S)$ throughout the chart, including $\rho=0$ and $x=y=0$. For every endpoint with $\rho>0$ outside the negative $x$-ray $\{(x,0):x\le 0\}$, the segment lies entirely in the punctured exterior and ODE uniqueness identifies $(\widetilde X,\widetilde S)$ with the given single-valued $(X,S)$; continuity on this dense open set extends the equality and the transport equations to the entire chart, including the axis and horizon (and away from the corners by the same argument).
\end{proof}

\paragraph{Asymptotic growth of stationary gauges.}
We also check that the reconstructed stationary gauge vector field $X$ grows at most linearly in asymptotically Cartesian coordinates, preserving the asymptotically flat class. Setting $S_{ab} = \nabla_{[a}X_{b]}$, the inhomogeneous Killing-transport system along Cartesian radial rays gives
\[
  |X'| \lesssim |S| + r^{-2}|X| + r^{-1}, \qquad
  |S'| \lesssim r^{-3}|X| + r^{-2}(|S| + 1),
\]
using $H = O_\sym(r^{-1})$, $\nabla H = O(r^{-2})$, and $\mathrm{Riem} = O(r^{-3})$. Integrating the first inequality yields $|X(r)| \le C r\bigl(1 + \sup_{[r_0,r]}|S|\bigr)$, and Gronwall's lemma on the second inequality gives $S = O(1)$ and $X = O(r)$. From $\D_i S = O(r^{-2})$, the radial limit $S_\infty$ exists and is direction-independent, so $\D_i X_b = (S_\infty)_{ib} + O(r^{-1})$, allowing an asymptotic rotation or constant skew derivative $S_\infty$ within the admissible gauge class.

\paragraph{Magnetic charge, exactness, and converse.}
The constant duality rotation $f = \tilde c\,{*F}$ left by Lemma~\ref{duality} changes the magnetic flux $\int_{S^2} F$ because $Q \neq 0$. It corresponds to the magnetic Kerr--Newman parameter $\delta P_{\rm mag}$ in the field-strength formulation, and is excluded by Stokes' theorem whenever $f = d\alpha$ for a global smooth one-form $\alpha$. After subtracting the parameter variation and metric gauge, the residual closed one-form $\gamma$ is globally exact because $H^1(\R^2\times S^2) = 0$. Projecting onto the prescribed azimuthal mode $m$ preserves gauge equivalence: for $a\neq 0$ only the axisymmetric spin $\delta a$ enters, whereas at $a=0$ the three spin components transform as the standard $\C^3$ vector representation ($m\in\{0,\pm 1\}$). Conversely, differentiating exact regular Kerr--Newman families (in a shared ingoing-to-AF coordinate identification, rotated by $SO(3)$ at $a=0$) produces admissible perturbations realizing every claimed parameter direction.

\paragraph{Linear independence of the parameter variations.}
Finally, we verify that the parameter directions $(\delta M, \delta Q, \delta a)$ (or $(\delta M, \delta Q, \delta\mathbf{J})$ at $a=0$, plus $\delta P_{\rm mag}$ for field strengths) are linearly independent even modulo the permitted global gauges (including asymptotic rotations). Suppose a linear combination of parameter tangents is pure gauge, $(\Lie_X g, \Lie_X F)$:
\begin{enumerate}[label=(\arabic*)]
\item \emph{Electric and magnetic charges:} Both $\int_{S^2} F$ and $\int_{S^2} {*F}$ on a sphere homologous to spatial infinity are diffeomorphism-invariant (since $\Lie_X F = d(\iota_X F)$ and $\Lie_X {*F} = d(\iota_X {*F})$ are exact). Thus $\delta Q = \delta P_{\rm mag} = 0$.
\item \emph{Spin:} On an electric Kerr--Newman family of fixed $Q\neq 0$, the complex scalar $D := (Q/(2\varphi))^{1/2}$ formed from the Maxwell invariant of Lemma~\ref{primary} (with the background branch) equals $r - ia\cos\theta$. For a real pure gauge, $\Im D = -a\cos\theta$ varies by the scalar Lie derivative $X(-a\cos\theta)$. When $a\neq 0$, $d(a\cos\theta) = 0$ at either pole, so evaluating an axial parameter variation at a pole gives $\delta a = 0$ (as $X$ is regular there). When $a=0$, the background $\Im D$ vanishes, so $\Lie_X(\Im D) = 0$, whereas an arbitrary spin tangent gives $-\delta\mathbf{a}\cdot\hat{\mathbf{n}}$ on $S^2$, forcing $\delta\mathbf{a} = 0$ (i.e., $\delta\mathbf{J} = 0$).
\item \emph{Mass:} Near infinity, the scalar $\Psi_2$ (defined as the smooth branch of the square root of the complex quadratic Weyl invariant divided by its Kerr--Newman normalization) satisfies $Q^2/\bar D - \Psi_2 D^3 = M$ on the Kerr--Newman family. Because $M$ is constant on the background, its Lie derivative along any $X$ is zero, forcing $\delta M = 0$.
\end{enumerate}
Complexification yields the same linear independence for complex amplitudes. This completes the proof of Theorem~\ref{tstat}.

\begin{remark}[Pointwise invariants vs.\ global boundary conditions]\label{subsec:nulldirs}
Pointwise values of the two middle scalars $(\Psi_2^{(1)},\Phi_1^{(1)})$ alone do not separate Kerr--Newman parameter tangents from local gauges: the two combinations
\[
  N_1 = \D_a + \Lie_X \quad (X^\theta = a^{-1}\cot\theta), \qquad
  N_2 = 3M\D_M + 2Q\D_Q + a\D_a + \Lie_{r\D_r}
\]
annihilate both $(\Psi_2^{(1)},\Phi_1^{(1)})$ (for $N_2$, via the scaling $(M,Q,r,y)\mapsto(\lambda^3 M,\lambda^2 Q,\lambda r,\lambda y)$). Global admissibility excludes both: $N_1$ is singular on the rotation axes, while $r\D_r = x^i\D_i$ is a spatial dilation giving $(N_2 g)_{ij} = 2\delta_{ij} + O_\sym(r^{-1})$ without a $dt^2$ partner, violating asymptotic flatness (and shifting the global flux $\int_{S^2}*F$).
\end{remark}

\begin{proof}[Proof of Corollary~\ref{combined}]
Let $(h,\alpha)$ (or $(h,f)$) be a geometric mode with $\Im\omega \ge 0$ satisfying Definition~\ref{gbc}. By Lemma~\ref{bridge} (combining Theorem~\ref{main} on $\Im\omega > 0$ with Hintz's real-axis theorem \cite{H} on $\Im\omega = 0$), both coupled spin systems \eqref{orig} vanish in the phantom gauge. If $\omega\neq 0$, Theorem~\ref{trec} implies that the mode is pure gauge. If $\omega=0$, Theorem~\ref{tstat} classifies the mode as pure gauge plus the stated Kerr--Newman parameter variations.
\end{proof}

%% file: sec7_scope.tex
\section{Concluding Remarks and Open Problems}\label{sec:scope}

In the outlook of \cite{H}, Hintz highlighted two ingredients needed to complete mode stability for subextremal charged Kerr--Newman black holes: extending real-axis mode exclusion to $\Im\omega>0$ despite the non-self-adjointness of the angular operator, and establishing a Wald-type reconstruction theorem \cite{Wald} for the coupled linearized Einstein--Maxwell system, as linear prerequisites toward adapting the nonlinear stability framework for subextremal Kerr \cite{HintzKerrStab}. Theorem~\ref{main} settles the open upper half plane directly via an un-diagonalized operator-pencil Laplace identity, and Theorems~\ref{trec}--\ref{tstat} establish geometric reconstruction and stationary kernel classification across $\Im\omega\ge 0$.

Several natural analytic problems remain between homogeneous mode stability (Corollary~\ref{combined}) and full time-domain linear or nonlinear stability:
\begin{enumerate}[label=(\arabic*)]
\item \emph{Quantitative resolvent bounds and decay.} Corollary~\ref{combined} classifies individual mode solutions $e^{-i\omega t+im\phi}$ on $\Im\omega\ge 0$. Passing to time-domain boundedness and decay requires uniform high-frequency and low-frequency resolvent estimates on the real axis, meromorphic continuation across $\Im\omega=0$, and physical-space energy/Morawetz estimates.
\item \emph{Gauge-fixed hyperbolic formulations.} Theorems~\ref{trec} and~\ref{tstat} classify geometric perturbations modulo smooth diffeomorphism and electromagnetic gauges (at $\omega=0$, preserving the asymptotically flat class $O_\sym(r^{-1})$, which includes asymptotic rotations and constant skew derivatives $S_\infty$). In a gauge-fixed evolution system such as generalized harmonic and Lorenz gauge, one must additionally rule out non-decaying constraint-preserving gauge-driver modes.
\item \emph{Extremal and uncharged limits.} As illustrated in Figure~\ref{fig:positivity}(b), the positivity ingredients in Section~\ref{sec:uhp} degenerate along both boundaries of the charged subextremal half-disk: as $a^2+Q^2\to M^2$, the horizon surface gravity, the large-$x$ coefficient $M^2-Q^2-a^2$ of $F-V^2$, and the Laplace decay margin $r_+-M$ vanish (and as $|Q|\to M$, the static angular margin $\sqrt{C^2+4}-(|C|+|Q|/M)$ closes linearly); as $Q\to 0$, both the phantom-gauge normalization $\Phi_1=Q/(2\bar\chi^2)$ and Hintz's rescaled parameter $C=3M/(2Q)$ become singular, even though mode stability holds separately on vacuum Kerr \cite{Whiting,SR,AMPW}. Developing a charge-regular upper-half-plane multiplier (compare \cite{Motohashi}) that interpolates uniformly down to $Q=0$ is an interesting direction for further work.
\end{enumerate}

%% file: app_algebra.tex
\section{Algebraic Details}\label{app:algebra}

This appendix records four algebraic derivations deferred from the main text: the proof of the kernel identity (Lemma~\ref{kernel}), the explicit spectrum of the static angular operator $A_0$ (Subsection~\ref{subsec:gap}), the Boyer--Lindquist divergence of the background Killing-spinor two-form $Y_0$ (Lemma~\ref{primary}), and the reduction of the linearized Einstein--Maxwell equations on Reissner--Nordstr\"om to the dipole system \eqref{dip} (Subsection~\ref{sec:examples}).

\subsection{Proof of Lemma~\texorpdfstring{\ref{kernel}}{4.4} (Kernel identity)}
Abbreviate $t_x = x+d$ by $t$, and set $y = x+2 = t-\beta$, $k_r = r - Q^2/M$, and $z = r - My/x$. Recall the identities
\[
  b^2 = \beta d, \qquad 2bC = 3d, \qquad dQ^2 = \beta M^2, \qquad d = \beta + 2.
\]
The bilinear transpose in $r$ of the third-order operator $L_r(\lambda) = \D_r^2(\Delta\D_r + j) - (R^2+\lambda^2)\D_r - (3R - i\epsilon\lambda)R'$ is
\[
  L_r(\lambda)^{\rm t} = (-\D_r\circ\Delta + j)\D_r^2 + \D_r\circ(R^2+\lambda^2) - (3R - i\epsilon\lambda)R'.
\]
Applying $L_r(\lambda)^{\rm t}$ to $E = e^{i\omega t r}$ (so $\D_r E = i\omega t E$) and dividing by $-i\omega t E$ gives
\begin{align*}
  -\frac{L_r(\lambda)^{\rm t} E}{i\omega t E}
  &= -i\omega t\bigl[j - \Delta' - i\omega t\Delta\bigr]
     - (R^2 + \lambda^2) + \frac{(R - i\epsilon\lambda)R'}{i\omega t}.
\end{align*}
Since $R = -\epsilon b\omega k_r + iC$ and $R' = -\epsilon b\omega$, we expand the last two terms separately:
\begin{align*}
  -(R^2 + \lambda^2) &= -b^2\omega^2 k_r^2 + 2i\epsilon b C\omega k_r + C^2 - \lambda^2, \\
  \frac{(R - i\epsilon\lambda)R'}{i\omega t}
  &= -\frac{ib^2\omega k_r}{t} + \frac{b}{t}(\lambda - \epsilon C).
\end{align*}
Meanwhile, substituting $j - \Delta' = \tfrac{3\epsilon - 1}{2}\Delta' - 2i\widetilde K = (3\epsilon - 1)(r-M) + 2i\bigl((r^2+a^2)\omega - am + \beta\omega\Delta\bigr)$ into $-i\omega t[j - \Delta' - i\omega t\Delta]$ and collecting powers of $\omega$ yields
\[
  -\frac{L_r(\lambda)^{\rm t} E}{i\omega t E}
  = \omega^2 D_2 + i\omega D_1 - 2am t\,\omega + C^2 - \lambda^2 + \frac{b}{t}(\lambda - \epsilon C),
\]
where
\begin{align*}
  D_2 &= 2t(r^2+a^2) - t(t-2\beta)\Delta - b^2 k_r^2, \\
  D_1 &= (1 - 3\epsilon)t(r-M) + \Bigl(2\epsilon bC - \frac{b^2}{t}\Bigr)k_r.
\end{align*}

On the left-hand side of \eqref{eq:kernel_id}, $\D_x(GE)/(GE) = i\omega(r - M - 2M/x) = i\omega z$, $z'(x) = 2M/x^2$, $P/W = xy$, and $P'/P = 1/x - 1/t + (1-3\epsilon)/y$. Therefore
\[
  \frac{\D_x(P\D_x(GE))}{WGE}
  = -xy\,\omega^2 z^2 + i\omega\Bigl(\frac{2My}{x} + B_1 z\Bigr),
  \qquad B_1 := y + (1-3\epsilon)x - \frac{xy}{t}.
\]
To match the $\omega^2$ and $i\omega$ terms, it suffices to verify $D_2 = F - xy z^2$ and $D_1 = 2My/x + B_1 z$:
\begin{itemize}[leftmargin=1.8em]
\item \emph{Matching $D_2$ and $F - xy z^2$:} Expanding $D_2$ as a quadratic polynomial in $r$ using $\Delta = r^2 - 2Mr + a^2 + Q^2$ and $k_r = r - Q^2/M$:
  \begin{align*}
    \text{coeff.\ of } r^2 &: \quad 2t - t(t-2\beta) - b^2 = t(2 + 2\beta - t) - \beta d = -(t-d)(t-\beta) = -xy, \\
    \text{coeff.\ of } r   &: \quad 2M\bigl(t(t-2\beta) + b^2 Q^2/M^2\bigr) = 2M\bigl(t(t-2\beta) + \beta^2\bigr) = 2M(t-\beta)^2 = 2My^2, \\
    \text{constant term}   &: \quad 2ta^2 - t(t-2\beta)(a^2+Q^2) - b^2 Q^4/M^2.
  \end{align*}
  For the constant term, the $a^2$-part is $a^2 t(2 + 2\beta - t) = -a^2 t(x - \beta)$, and the $Q^2$-part is $-Q^2\bigl(t(t-2\beta) + \beta^2\bigr) = -Q^2 y^2$ (using $b^2 Q^2/M^2 = \beta^2$). On the other hand,
  \begin{align*}
    F - xy z^2 &= \Bigl(\frac{M^2 y^3}{x} - Q^2 y^2 - a^2 t(x-\beta)\Bigr)
                  - xy\Bigl(r^2 - \frac{2My}{x}r + \frac{M^2 y^2}{x^2}\Bigr) \\
               &= -xy\, r^2 + 2My^2 r - Q^2 y^2 - a^2 t(x-\beta),
  \end{align*}
  which agrees with $D_2$ term by term.

\item \emph{Matching $D_1$ and $2My/x + B_1 z$:} In $D_1$, the coefficient of $r$ is
  \[
    (1-3\epsilon)t + 2\epsilon bC - \frac{b^2}{t} = (1-3\epsilon)t + 3\epsilon d - \frac{\beta d}{t}.
  \]
  Comparing with $B_1 = (t-\beta) + (1-3\epsilon)(t-d) - (t-d)(t-\beta)/t$, expanding $(t-d)(t-\beta)/t = t - d - \beta + \beta d/t$ gives
  \[
    B_1 = (1-3\epsilon)t + 3\epsilon d - \frac{\beta d}{t},
  \]
  so the $r$-coefficients match. For the constant terms, dividing $D_1|_{r=0}$ by $M$ gives
  \[
    -(1-3\epsilon)t - \Bigl(3\epsilon d - \frac{\beta d}{t}\Bigr)\frac{Q^2}{M^2}
    = -(1-3\epsilon)t - 3\epsilon\beta + \frac{\beta^2}{t}
    = -t + 3\epsilon y + \frac{\beta^2}{t},
  \]
  using $dQ^2/M^2 = \beta$ and $t-\beta = y$. Dividing $(2My/x + B_1 z)|_{r=0} = M(2 - B_1)y/x$ by $M$ gives
  \[
    \frac{y}{x}\Bigl(2 - y - (1-3\epsilon)x + \frac{xy}{t}\Bigr)
    = \frac{y}{x}\Bigl(-(2-3\epsilon)x + \frac{xy}{t}\Bigr)
    = -(2-3\epsilon)y + \frac{y^2}{t},
  \]
  since $2-y = -x$. Finally, $(y^2 - \beta^2)/t = (y-\beta)(y+\beta)/t = y-\beta$ (as $y+\beta = t$), so
  \[
    -(2-3\epsilon)y + \frac{y^2}{t} - \Bigl(-t + 3\epsilon y + \frac{\beta^2}{t}\Bigr)
    = -2y + t + (y-\beta) = t - y - \beta = 0.
  \]
\end{itemize}
This completes the proof of Lemma~\ref{kernel}.

\subsection{Exact spectrum of the static angular operator \texorpdfstring{$A_0$}{A0}}\label{app:a0_spec}
Set $c=\epsilon m$, $x=\cos\theta$, $\alpha_N=|2+c|$, $\alpha_S=|2-c|$, and $l_0=(\alpha_N+\alpha_S)/2=\max(2,|m|)$. On the $e_-$-component of Lemma~\ref{gap}, $L_0^2=-\D_\theta^2+T^2-T'$. Substituting $h=w p(x)$ with $w=\sqrt{\sin\theta}(1-x)^{\alpha_N/2}(1+x)^{\alpha_S/2}$ yields the Jacobi differential operator
\[
 w^{-1}L_0^2(wp)=-(1-x^2)p''+
 \bigl[\alpha_N-\alpha_S+(\alpha_N+\alpha_S+2)x\bigr]p'
 +(l_0-1)(l_0+2)p.
\]
On polynomials in $x$, this operator is upper triangular by degree with distinct diagonal entries $E_n=(n+l_0-1)(n+l_0+2)$ ($n\ge 0$), so it admits a polynomial eigenfunction $p_n$ of every degree $n\ge 0$, and multiplication by $w$ identifies $L^2((0,\pi),d\theta)$ with $L^2((-1,1),(1-x)^{\alpha_N}(1+x)^{\alpha_S}dx)$, in which polynomials are dense. Near each pole, $w p_n$ vanishes at rate $q^{1/2+\alpha_{N,S}}$; its first-order image $(\D_\theta+T)(wp_n)$ lies in $L^2$ (when $\alpha_{N,S}=0$, the leading derivative cancels against $T$, leaving $O(q^{3/2})$), and $L_0^2(wp_n)=E_n wp_n\in L^2$, placing $wp_n e_-\in\Dom(L_0^2)=\Dom(A_0^2)$ by Lemma~\ref{domain}. For each normalized $f_n=wp_n e_-$, the two-plane $\operatorname{span}\{f_n,L_0 f_n/\sqrt{E_n}\}$ is invariant under $A_0=L_0-C\sigma_x$ with matrix $\bigl(\begin{smallmatrix}C&\sqrt{E_n}\\ \sqrt{E_n}&-C\end{smallmatrix}\bigr)$, contributing eigenvalues $\pm\sqrt{C^2+(l-1)(l+2)}$ for $l=n+l_0\ge\max(2,|m|)$. These two-planes exhaust the $e_-$-sector; any orthogonal eigenvector of $A_0$ lies purely along $e_+$ and gives the unpaired level $\mu=-C$ when $|m|\le 1$.

\subsection{Background divergence of the Killing-spinor two-form \texorpdfstring{$Y_0$}{Y0}}
In Lemma~\ref{primary}, we normalize $Y_0^{ab} = \bar\chi(\ell\wedge n - m_{\rm NP}\wedge\bar m_{\rm NP})^{ab}$. The unit bivector $\ell\wedge n - m_{\rm NP}\wedge\bar m_{\rm NP}$ has equal $(\ell,n)$ and $(\bar m_{\rm NP}, m_{\rm NP})$ contractions, matching Hintz's $\Phi_1$. In Boyer--Lindquist coordinates $(t,r,\theta,\phi)$, it reads
\[
  (\ell\wedge n - m_{\rm NP}\wedge\bar m_{\rm NP})
  = \frac{1}{\Sigma}\Bigl\{\D_r\wedge\bigl((r^2+a^2)T + a\Phi\bigr)
    + i\D_\theta\wedge\bigl(a\sin\theta\,T + \csc\theta\,\Phi\bigr)\Bigr\}.
\]
Writing $D = \bar\chi = r - ia\cos\theta$ and using $\sqrt{|\det g|} = \Sigma\sin\theta$, the covariant divergence
\[
  \nabla_a Y_0^{ab} = \frac{1}{\Sigma\sin\theta}\,\D_a(\Sigma\sin\theta\,Y_0^{ab})
\]
has vanishing $r$- and $\theta$-components by stationarity and axisymmetry, while its $t$- and $\phi$-components are
\begin{align*}
  (\nabla\cdot Y_0)^t &= \frac{(r^2+a^2)D_r + 2rD + ia(D_\theta\sin\theta + 2D\cos\theta)}{\Sigma} \\
                       &= \frac{(r^2+a^2) + 2r(r-ia\cos\theta) + ia\bigl(ia\sin^2\theta + 2(r-ia\cos\theta)\cos\theta\bigr)}{r^2+a^2\cos^2\theta}
                       = 3, \\
  (\nabla\cdot Y_0)^\phi &= \frac{a D_r + i D_\theta/\sin\theta}{\Sigma}
                          = \frac{a + i(ia\sin\theta)/\sin\theta}{\Sigma} = 0.
\end{align*}
Hence $\nabla_a Y_0^{ab} = 3T^b$, with zero azimuthal component.

\subsection{Reduction of the Reissner--Nordstr\"om axial-dipole ansatz}
For the first-order stationary axial-dipole ansatz in Subsection~\ref{sec:examples},
\[
  g_\eta = -f_R\,dt^2 + \frac{dr^2}{f_R} + r^2\bigl\{d\theta^2 + \sin^2\theta(d\phi - \eta w(r)\,dt)^2\bigr\}, \qquad
  A_\eta = -\frac{Q}{r}\,dt + \eta p(r)\sin^2\theta\,d\phi,
\]
with $f_R = 1 - 2M/r + Q^2/r^2$, the only perturbed contravariant Maxwell components are
\[
  \dot F^{r\phi} = \frac{f_R p' - Q w}{r^2}, \qquad
  \dot F^{\theta\phi} = \frac{2p\cos\theta}{r^4\sin\theta}.
\]
The $\phi$-component of $\nabla_a F^{ab} = 0$ therefore reads
\[
  \frac{1}{r^2\sin\theta}\Bigl[\D_r\bigl(r^2\sin\theta\,\dot F^{r\phi}\bigr)
  + \D_\theta\bigl(r^2\sin\theta\,\dot F^{\theta\phi}\bigr)\Bigr]
  = \frac{1}{r^2}\Bigl[(f_R p')' - Q w' - \frac{2p}{r^2}\Bigr] = 0,
\]
giving the first equation of \eqref{dip}.

For the linearized Einstein equations, use the stationary $3+1$ spatial splitting \cite[Ch.~10]{WaldGR}. The spatial metric, lapse $\sqrt{f_R}$, and electric covector are unperturbed, while the shift variation is $-w\D_\phi$. Consequently, the only nonzero first-order extrinsic curvature component (and its transpose) is
\[
  \dot K_{r\phi} = -\frac{r^2\sin^2\theta\,w'}{2\sqrt{f_R}}.
\]
Because the background magnetic field and extrinsic curvature vanish, and the energy density and spatial stresses contain no first-order electric--magnetic cross term, neither the Hamiltonian constraint nor the spatial evolution equations receive a first-order perturbation. The only nontrivial equation is the $\phi$-momentum constraint, which equates $\nabla_j \dot K^j{}_\phi$ to the Poynting flux $2 E_r B_\theta / \sqrt{f_R}$:
\[
  -\frac{\sqrt{f_R}\sin^2\theta}{2r^2}(r^4 w')'
  = -\frac{2Q\sqrt{f_R}\sin^2\theta}{r^2}\,p',
\]
giving the second equation $(r^4 w')' = 4Qp'$ of \eqref{dip}.